\documentclass[aps,prl,twocolumn,superscriptaddress,longbibliography,nofootinbib]{revtex4-2}

\usepackage{amsmath,amssymb,amsthm}
\usepackage{graphicx}
\graphicspath{{figures/}}
\usepackage{booktabs}
\usepackage{multirow}
\usepackage{xcolor}
\usepackage{tikz}
\usetikzlibrary{arrows.meta,positioning,fit,calc,backgrounds}
\usepackage{listings}
\usepackage[colorlinks=true,linkcolor=blue!50!black,citecolor=blue!50!black,urlcolor=blue!50!black]{hyperref}

\newcommand{\wt}{\operatorname{wt}}

\newcommand{\GF}{\mathbb{F}_2}
\newcommand{\nkd}[3]{[[#1,#2,#3]]}
\newcommand{\nk}[2]{[[#1,#2]]}

\newcommand{\corrauthors}{%
\href{mailto:hongyehu@iphy.ac.cn}{hongyehu@iphy.ac.cn}; \href{mailto:shixinzhang@iphy.ac.cn}{shixinzhang@iphy.ac.cn}
}
\DeclareRobustCommand{\code}[1]{\textsf{code#1}}

\begin{document}

\title{Agent Is All You Need: \\ An Adaptive Learner for Code Distance Certification at Scale}

\author{Hong-Ye Hu}
\thanks{\corrauthors}
\affiliation{Institute of Physics, Chinese Academy of Sciences, Beijing 100190, China}
\author{Shi-Xin Zhang}
\thanks{\corrauthors}
\affiliation{Institute of Physics, Chinese Academy of Sciences, Beijing 100190, China}

\date{\today}

\begin{abstract}
Code distance quantifies the protection provided by a quantum error-correcting code, yet computing it exactly is NP-hard in general. For large quantum low-density parity-check codes, exact distances often remain unresolved. We introduce a language-model agent that analyzes code structures to design and implement tailored algorithms on the fly, reformulating both search strategies and pruning rules for each code. Across 30 codes with up to 32,768 qubits, including 25 with previously unresolved distances, the agent determines exact distances for 26 codes and improves the best published upper bounds for eight. On five benchmark code distance searches, it requires 4–22 min, whereas an exhaustive solver takes 18 and 30 min on two and reaches a four-hour limit on the remaining three. The pruning rules used in the lower-bound searches are formally verified in Lean 4, providing machine-checked guarantees of their validity. These results suggest a new route to certifiable optimization through adaptive algorithm design guided by problem structure.

\end{abstract}

\maketitle

\textit{Introduction.}---The distance $d$ of a quantum error-correcting code is the smallest number of physical qubits that an error must affect to change the encoded information without being detected~\cite{shor1995,calderbank1996,steane1996,gottesman1997,su2025}. It sets the code's guaranteed error-correction capability and is a key parameter governing logical error suppression~\cite{zhou2025,google2025below,he2025below}. Determining $d$ is therefore central to characterizing quantum code families~\cite{breuckmann2021}, including topological~\cite{kitaev2003,dennis2002}, hypergraph-product~\cite{tillich2014}, bivariate-bicycle~\cite{bravyi2024}, lifted-product~\cite{panteleev2021degenerate,panteleev2022good}, and quantum Tanner~\cite{leverrier2022tanner} codes. Yet computing $d$ is NP-hard in general for both classical~\cite{vardy1997} and quantum~\cite{kapshikar2023} codes. In practice, the distance of a large code is often known only through upper and lower bounds: upper bounds follow from explicit nontrivial logical operators, whereas lower bounds require analytical arguments or exhaustive searches. Despite recent advances in exact distance certification \cite{lee2026qedist,cheng2026}, closing the gap between these bounds remains challenging for many large quantum low-density parity-check (qLDPC) codes.

General-purpose code-distance certifiers~\cite{grassl2006,dumer2017,pryadko2022,hernando2026,lee2026qedist,cheng2026} operate within predefined search frameworks. Even with pruning, the cost of excluding all nontrivial logical operators of weight at most $w$ can grow roughly as $b^w$, where the effective branching factor $b$ depends on the code and the search procedure. On the codes studied here, increasing the cutoff by $\Delta w=2$ multiplies the work by about $3$--$15$ ($4.5$--$6.4$ for QEDist on the benchmark codes; SM). Further gains can come from reformulating the search around the structure of a particular code---its symmetries, product or lift construction, and Tanner-graph geometry---to obtain a much smaller search space while preserving completeness. Such reformulations, however, often require substantial manual analysis to develop and justify, limiting their systematic application across diverse code families and instances.

Here we show that the development of such tailored searches can be automated by a language-model agent~\cite{vaswani2017,yao2023react}, inspired by recent advances in automated program discovery~\cite{romera2024funsearch,novikov2025alphaevolve,liu2026llmqldpc}. Given only the check matrices and any available published bounds, the agent analyzes the code structure, constructs low-weight logical operators, and designs, implements, and benchmarks a certification search on the fly. The agent adapts at two levels. For each code, it develops the search formulation and pruning rules around that code's structure. Across codes, it builds on a persistent memory of analyses and programs accumulated from previous runs. At the end of each run, this memory is updated with the agent's findings and tools, substantially reducing the time required to solve new members of previously encountered code families. The search rules are verified independently of the solver agent through machine-checked proofs in Lean~4~\cite{demoura2021lean4}, a proof assistant also used in recent AI-assisted mathematics~\cite{hubert2025alphaproof}. Where computationally feasible, we additionally rerun the complete lower-bound search using an implementation whose correctness has been proved in Lean~4.

\textit{Problem.}---A Calderbank--Shor--Steane (CSS) code on $n$ qubits is specified by binary check matrices $H_X$ and $H_Z$ satisfying $H_XH_Z^{\mathsf T}=0$ over $\GF$~\cite{calderbank1996,steane1996}. A nontrivial $Z$-type logical operator is represented by a vector $v\in\GF^n$ satisfying $H_Xv=0$ and $v\notin\operatorname{rowspace}(H_Z)$. Its Hamming weight $\wt(v)$ counts the qubits on which it acts nontrivially. The minimum weight of such an operator defines the $Z$-distance $d_Z$; exchanging $H_X$ and $H_Z$ defines $d_X$, and the code distance is $d=\min(d_X,d_Z)$. Certifying a claimed distance $D$ requires matching upper and lower bounds: (i) an explicit nontrivial logical operator of weight $D$ in at least one sector, establishing $d\le D$, and (ii) a proof that neither sector contains a nontrivial logical operator of weight below $D$, establishing $d\ge D$. A self-contained introduction is provided in the Supplemental Material (SM).

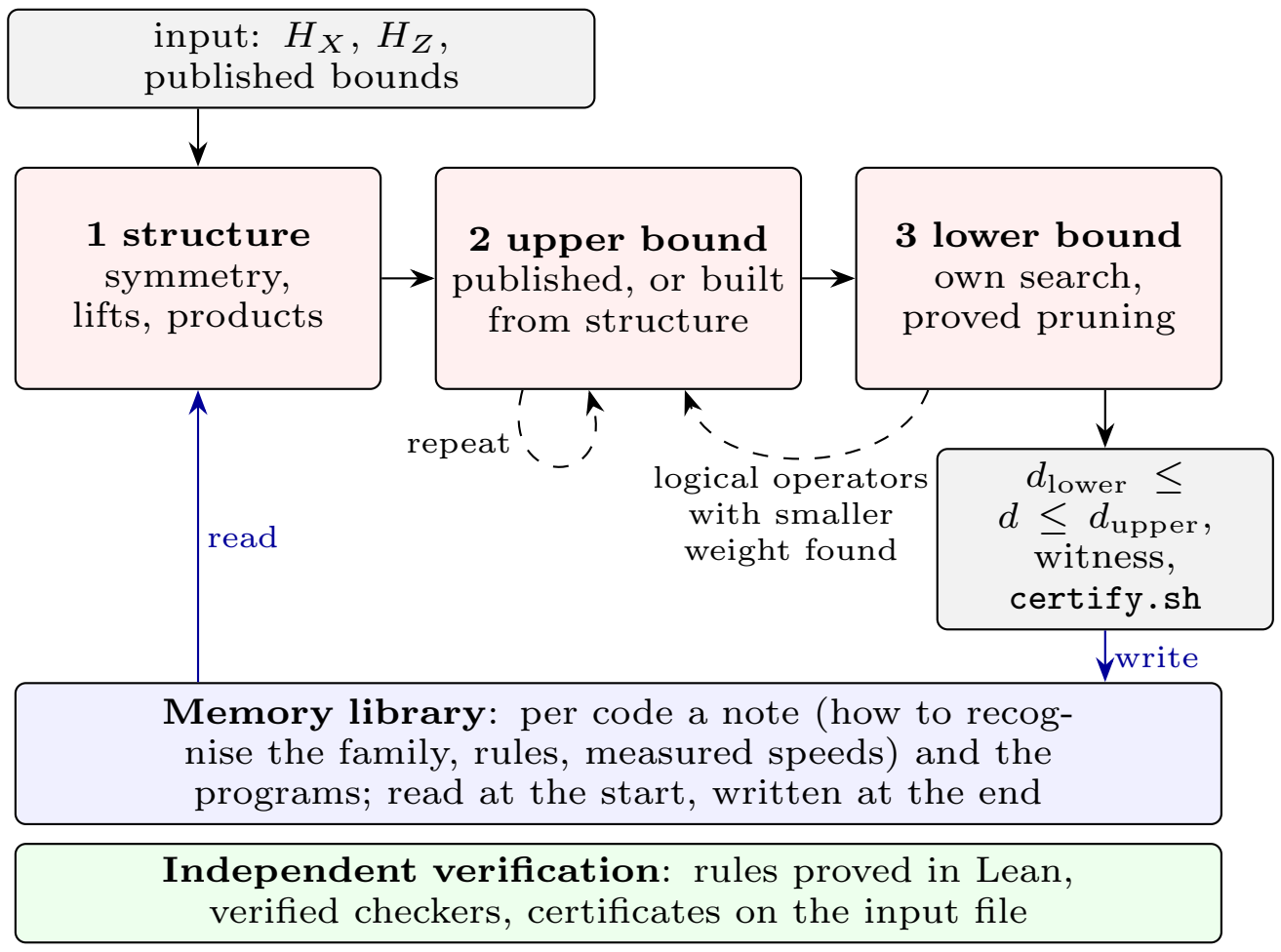
\begin{figure}[t]
\centering
\begin{tikzpicture}[
  font=\fontsize{6.6}{7.8}\selectfont, >=Stealth,
  box/.style={draw, rounded corners=2pt, align=center, inner sep=2.5pt, font=\fontsize{6.6}{7.8}\selectfont},
  ph/.style={box, fill=red!6, text width=2.3cm, minimum height=1.5cm},
  lab/.style={font=\fontsize{6.2}{7}\selectfont, inner sep=1.5pt}]
\node[ph] (p1) at (1.3,0) {\textbf{1 structure}\\symmetry, lifts, products};
\node[ph] (p2) at (4.15,0) {\textbf{2 upper bound}\\published, or built from structure};
\node[ph] (p3) at (7.0,0) {\textbf{3 lower bound}\\own search, proved pruning};
\node[box, fill=gray!10, text width=3.8cm, anchor=south] (in) at (2.0,1.15) {input: $H_X$, $H_Z$, published bounds};
\node[box, fill=gray!10, text width=2.1cm, anchor=north] (out) at (7.45,-1.15)
  {$d_{\rm lower}\le d\le d_{\rm upper}$,\\witness, \texttt{certify.sh}};
\node[box, fill=blue!6, text width=8.0cm, anchor=north] (mem) at ([yshift=-0.35cm]4.15,0 |- out.south)
  {\textbf{Memory library}: per code a note (how to recognise the family, rules, measured speeds) and the
  programs; read at the start, written at the end};
\node[box, fill=green!7, text width=8.0cm, anchor=north] (ver) at ([yshift=-0.12cm]4.15,0 |- mem.south)
  {\textbf{Independent verification}: rules proved in Lean, verified checkers, certificates on the input file};
\draw[->] (in.south -| p1) -- (p1.north);
\draw[->] (p1) -- (p2); \draw[->] (p2) -- (p3);
\draw[->, dashed] ([xshift=-0.75cm]p3.south) to[out=-110, in=-70] node[lab, below, align=center, xshift=-3pt]{logical operators\\with smaller\\weight found} ([xshift=0.45cm]p2.south);
\draw[->, dashed] ([xshift=-0.65cm]p2.south) to[out=-105, in=-75, looseness=4] node[lab, left, pos=0.25, xshift=-1pt]{repeat} ([xshift=-0.2cm]p2.south);
\draw[->] (out.north |- p3.south) -- (out.north);
\draw[->, blue!60!black] (mem.north -| p1) -- node[lab, right]{read} (p1.south);
\draw[->, blue!60!black] (out.south) -- node[lab, right]{write} (out.south |- mem.north);
\end{tikzpicture}
\caption{The agentic solver. The upper bound is improved repeatedly, and the search of phase 3 can itself find logical operators with smaller weight (dashed). The harness supplies the check matrices and, for codes from the literature, the
published bounds. The agent verifies every reported operator and files the agent's note and programs in the memory library.
Lower bounds are then formally verified independently.}
\label{fig:agent}
\end{figure}

\textit{The agentic certifier.}---The agent (\texttt{gpt-6.2-astra} at extra-high reasoning effort) operates in a sandbox with only three tools: execute a command, write a file, and read a file. Its programs may use up to $48$ CPU cores; network access is disabled, and the use of existing distance software is prohibited. The agent is instructed to organize the search into three phases (Fig.~\ref{fig:agent}): (1) identify structural features, including symmetries, classes of checks with disjoint supports, product or lift coordinates, short cycles, and parity constraints; (2) verify any available published logical operators and seek lower-weight operators using orbits, lifts, or shortened kernels, checking each candidate and retaining the lightest valid witness; and (3) certify a lower bound through a search tailored to the code, using customized pruning and measuring cost growth before selecting a weight cutoff. Phase~3 can also tighten the upper bound by discovering a lighter logical operator within the search range (e.g., \code{27}: $32\to28$, \code{28}: $36\to30$), allowing the distance interval to narrow from both sides. The agent returns the bounds, a logical-operator witness, and the program implementing the exhaustive lower-bound search. Reported times include the agent's reasoning time and the execution time of its programs, but exclude the formal verification described below.

Memory is the only state carried between code instances. After each run, the agent saves reusable programs and a note of at most 60 lines describing how to recognize the code family, which reformulations and pruning rules worked, and which approaches failed. Existing entries are never modified, and a frozen snapshot is stored after every run, making the memory history auditable. The memory was initialized with a single entry from a pilot search on one code. All reported times correspond to runs with memory enabled.

\textit{Why specialization matters.}---A common exhaustive-search strategy grows candidate supports through unsatisfied checks, one qubit at a time. In a fixed CSS sector, a minimum-weight logical support contains no nonempty proper undetectable subset and overlaps at most half the support of any same-type stabilizer generator. A partial support with $s$ unsatisfied checks also requires at least $\lceil s/c\rceil$ additional qubits, where $c$ is the maximum column weight of the relevant check matrix. These constraints provide general pruning rules. On the $\nkd{144}{12}{12}$ bivariate-bicycle code~\cite{bravyi2024}, a plain growth search visits $3.7\times10^{7}$ nodes to exclude logical operators of weight at most $11$. Successively adding translation symmetry, the counting bound, and the stabilizer bound reduces this to $5.5\times10^{6}$, $2.1\times10^{5}$, and $1.8\times10^{5}$ nodes, respectively. The agent supplements these general rules with rules tailored to each code's structure: across the $30$ codes, its programs contain approximately $330$ rules supported by $28$ formally verified lemmas.

Larger gains come from \emph{reformulation}, which changes the objects being enumerated. Consider a sector whose check matrix has column weight three and whose checks overlap pairwise on at most one qubit. Pairing the qubits of an undetectable support within each check produces a simple cubic graph on $\wt(v)$ vertices. For $\wt(v)\le45$, the Moore bound~\cite{alon2002moore} guarantees a cycle of length at most $8$, implying that the support contains a chordless Tanner cycle involving at most $8$ qubits. The search can therefore start from representatives of short-cycle orbits under code symmetries---a few thousand in the instances studied---and discard extensions containing a cycle shorter than the chosen root. For the Okada--Kasai lifts studied here~\cite{okada2026affine,lee2026design}, cutting along a class of disjoint checks reduces each slice to a union of cycles in a small bipartite graph. For the hypergraph-product instances, suitable projections onto nonzero codewords of classical factors provide the required lower bounds without searching the full quantum code~\cite{tillich2014}. In the 4D toric code of linear size $L$, odd overlap with a suitable family of $L^2$ disjoint fibers gives $d\ge L^2$. The agent identified each of these reformulations automatically from the check matrices.

\begin{figure*}[t]
\centering
\includegraphics[width=\textwidth]{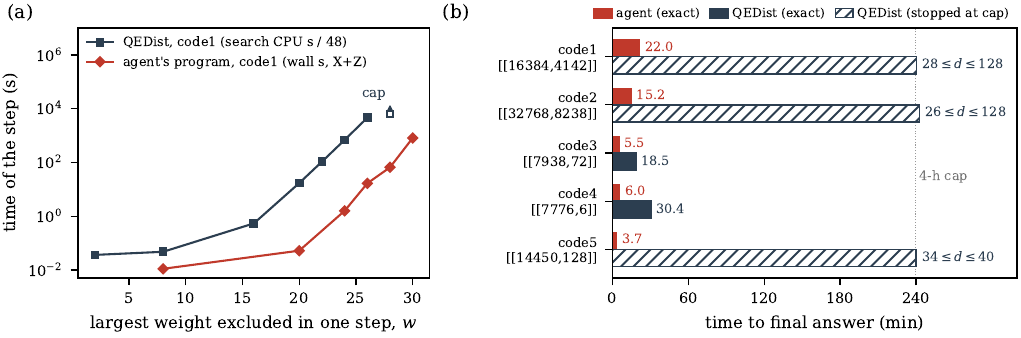}
\caption{Agent versus exhaustive search, 48 CPU cores on both sides. (a)~Cost of one exclusion step on \code{1}, an
$\nk{16384}{4142}$ Okada--Kasai lift (squares; the weight-28 step was
stopped by the 4-h cap), and the agent's program (diamonds; $X$ and $Z$ sectors added). At $w=26$ the agent's program is
about $275$ times faster. (b)~Time to the final answer on the five benchmark codes.
Agent times include thinking; QEDist times are wall-clock after its one-off compile. Hatched bars stopped at the
4-h cap (dotted line) with the interval shown.}
\label{fig:bench}
\end{figure*}

\textit{Benchmark against an existing solver.}---We first benchmarked the agent on five codes with distances $d=32$--$40$ (Fig.~\ref{fig:bench}).
The distances of the hypergraph products of cyclic codes, \code{3} ($d=32$) and \code{5} ($d=40$)~\cite{tillich2014}, and the 4D toric code, \code{4} ($L=6$, $d=36$)~\cite{dennis2002}, follow from known theorems. \code{1} and \code{2}, with parameters $\nk{16384}{4142}$ and $\nk{32768}{8238}$, respectively, are new instances of the Okada--Kasai construction~\cite{okada2026affine,lee2026design} generated in this work, both with $d=32$. For comparison, we ran QEDist~\cite{lee2026qedist}, a recent exact distance solver, with the same allocation of $48$ CPU cores and a time limit of $4$~h per CSS code.

The agent obtained matching upper and lower bounds for all five codes in $3.7$--$22.0$~min per code ($52$~min in total). QEDist completed \code{3} and \code{4}, taking $3.4$ and $5.1$ times as long as the agent, respectively. It reached the time limit on \code{1}, \code{2}, and \code{5}, leaving the unresolved intervals $28\le d\le128$, $26\le d\le128$, and $34\le d\le40$, respectively. Figure~\ref{fig:bench}(a) illustrates the source of the speedup: the two searches exhibit similar growth factors as the weight cutoff increases, but the agent's reformulation lowers the scale of the search cost by two to three orders of magnitude. The agent's program excludes all weights up to $30$ in $13.5$~min (hence $d\ge32$, since every logical operator of this code has even weight), whereas QEDist does not complete its search at weight $28$ within $1.8$~h. The run on \code{5} also illustrates reuse across codes: the agent reused the product argument stored after \code{3} and completed the run in $3.7$~min.

\begin{table*}[t]
\caption{Codes whose distance is open in the literature. ``Published'' is the best interval stated in the cited
sources as of Nov 2026 ($^{\ast}$: code without a published lower bound; for \code{14}--\code{17} the lower bounds are those of the QECdb database~\cite{qecdb}, while the agent was given the challenge certificates' $26$, $26$, $24$ and $26$). ``Agent'' is the agent's result:
the upper bound is always a logical operator verified by the harness; boldface marks an exact value, and
$\dagger$ a logical operator with smaller weight than any published. Times are thinking plus compute for the agent. ``Check'' states how the agent's lower bound is backed, with all checks finished: L1, machine-checked at the claimed distance; L2$\,{\ge}x$, rules machine-checked and a verified checker accepted below the claimed bound due to the time limitation.}
\label{tab:open}
\begin{ruledtabular}
\begin{tabular}{llrlllr}
Code & Family [source] & $[[n,k]]$ & Published & Agent & Time (min) & Check \\
\colrule
\code{6}  & generalized hypergraph product B3~\cite{panteleev2021degenerate,lee2026qedist} & $[[1270,28]]$ & $24\le d\le46$ & $\mathbf{42}^{\dagger}$ & $82.4$ & L1 \\
\code{7}  & Kasai pair-partition extension~\cite{kasai2026pp,lee2026design} & $[[1270,260]]$ & $34\le d\le70$ & $32\le d\le48^{\dagger}$ & $180.7$ & L1 \\
\code{8}  & lifted product $P^{35}_{3,4}$~\cite{lee2026ls,lee2026qedist} & $[[875,35]]$ & $21\le d\le35$ & $\mathbf{35}$ & $38.1$ & L1 \\
\code{9}  & lifted product $R^{21}_{4,5}$~\cite{lee2026ls,lee2026qedist} & $[[861,45]]$ & $23\le d\le26$ & $\mathbf{26}$ & $7.0$ & L1 \\
\code{10} & Okada--Kasai lift~\cite{okada2026lift,lee2026design} & $[[10240,4108]]$ & $18\le d\le32$ & $\mathbf{32}$ & $124.8$ & L1 \\
\code{11} & lifted product $M^{45}_{5,9}$~\cite{lee2026ls,lee2026qedist} & $[[4770,784]]$ & $22\le d\le50$ & $\mathbf{46}^{\dagger}$ & $98.2$ & L2$\,{\ge}22$ \\
\code{12} & lifted product $P^{91}_{3,7}$~\cite{lee2026ls,lee2026qedist} & $[[5278,1456]]$ & $19\le d\le70$ & $31\le d\le58^{\dagger}$ & $176.7$ & L2$\,{\ge}19$ \\
\code{13} & lifted product $P^{75}_{3,7}$~\cite{lee2026ls,lee2026qedist} & $[[4350,1200]]$ & $19\le d\le25$ & $\mathbf{25}$ & $18.0$ & L1 \\
\code{14} & generalized bicycle, $\mathbb{Z}_{315}$~\cite{qldpcchallenge,qecdb} & $[[630,12]]$ & $30\le d\le34$ & $\mathbf{34}$ & $3.6$ & L1 \\
\code{15} & generalized bicycle, $\mathbb{Z}_{465}$~\cite{qldpcchallenge,qecdb} & $[[930,18]]$ & $30\le d\le36$ & $\mathbf{36}$ & $3.9$ & L1 \\
\code{16} & generalized bicycle, $\mathbb{Z}_{279}$~\cite{qldpcchallenge,qecdb} & $[[558,10]]$ & $29\le d\le32$ & $\mathbf{32}$ & $2.7$ & L1 \\
\code{17} & bivariate bicycle, $\mathbb{Z}_{18}\!\times\!\mathbb{Z}_{15}$~\cite{qldpcchallenge,qecdb} & $[[540,8]]$ & $28\le d\le32$ & $\mathbf{32}$ & $5.6$ & L1 \\
\code{18} & bivariate bicycle, $\mathbb{Z}_{24}\!\times\!\mathbb{Z}_{24}$~\cite{webster2026,cheng2026} & $[[1152,4]]$ & $27\le d\le36$ & $\mathbf{36}$ & $3.5$ & L1 \\
\code{19} & bivariate bicycle, $\mathbb{Z}_{36}\!\times\!\mathbb{Z}_{36}$~\cite{webster2026,cheng2026} & $[[2592,8]]$ & $27\le d\le36$ & $\mathbf{36}$ & $4.7$ & L1 \\
\code{20} & bivariate bicycle, $\mathbb{Z}_{12}\!\times\!\mathbb{Z}_{36}$~\cite{webster2026,cheng2026} & $[[864,4]]$ & $27\le d\le40$ & $\mathbf{40}$ & $22.5$ & L1 \\
\code{21} & Okada--Kasai lift, $P=89$~\cite{kasai2026p89,lee2026design} & $[[1068,362]]$ & $26\le d\le84$ & $32\le d\le34^{\dagger}$ & $178.4$ & L2$\,{\ge}26$ \\
\code{22} & Okada--Kasai lifted product~\cite{okada2026lp,lee2026design} & $[[28800,62]]$ & $18\le d\le192$ & $54\le d\le144^{\dagger}$ & $179.0$ & L2$\,{\ge}38$ \\
\code{23} & mitten code~\cite{mitten2026,cheng2026} & $[[1200,240]]$ & $15\le d\le20$ & $\mathbf{20}$ & $13.9$ & L1 \\
\code{24} & Kasai affine permutation, $P=768$~\cite{kasai2026apm,kasai2026heuristic,lee2026design} & $[[9216,4612]]$ & $18\le d\le24$ & $\mathbf{24}$ & $56.4$ & L1 \\
\code{25} & generalized bicycle A1~\cite{panteleev2021degenerate} & $[[254,28]]$ & $14\le d\le20$ & $\mathbf{20}$ & $13.6$ & L1 \\
\code{26} & bivariate bicycle, $\mathbb{Z}_{28}\!\times\!\mathbb{Z}_{14}$~\cite{bravyi2024} & $[[784,24]]$ & $d\le24^{\ast}$ & $\mathbf{24}$ & $4.5$ & L1 \\
\code{27} & bivariate bicycle, $\mathbb{Z}_{24}\!\times\!\mathbb{Z}_{12}$~\cite{symons2025} & $[[576,12]]$ & $d\le32^{\ast}$ & $\mathbf{28}^{\dagger}$ & $5.3$ & L1 \\
\code{28} & bivariate bicycle, $\mathbb{Z}_{18}\!\times\!\mathbb{Z}_{18}$~\cite{symons2025} & $[[648,12]]$ & $d\le36^{\ast}$ & $\mathbf{30}^{\dagger}$ & $4.4$ & L1 \\
\code{29} & quantum Tanner, $C_5\!\rtimes\!C_4$~\cite{mian2026} & $[[720,6]]$ & $d\le30^{\ast}$ & $\mathbf{30}$ & $27.1$ & L1 \\
\code{30} & quantum Tanner, $C_4\!\rtimes\!C_4$~\cite{leverrier2025} & $[[576,28]]$ & $d\le24^{\ast}$ & $\mathbf{24}$ & $6.9$ & L1 \\
\end{tabular}
\end{ruledtabular}
\end{table*}

We then took, from a survey of the literature and public databases, the $25$ CSS
codes whose distance was either an interval or only an upper bound (Table~\ref{tab:open}). For each instance, the agent was supplied with the published bounds and the lowest-weight published logical operators. The codes were evaluated sequentially, with memory carried forward between runs. The agent obtained matching upper and lower bounds for $21$ of the $25$ codes, with a median runtime of $7$~min for these $21$ ($14$~min over all $25$). For \code{26}--\code{30}, these results establish the first reported nontrivial lower bounds. By constructing logical operators with smaller weights, the agent also improved the best published upper bounds for eight codes, including reductions from $46$ to $42$ for the Panteleev--Kalachev $\nk{1270}{28}$ code~\cite{panteleev2021degenerate}; from $84$ to $34$ for the $P=89$ Okada--Kasai code; from $192$ to $144$ for the $\nk{28800}{62}$ lifted-product code; and from $32$ to $28$ and $36$ to $30$, respectively, for two bivariate-bicycle codes~\cite{symons2025}. For the four unresolved codes, \code{7}, \code{12}, \code{21}, and \code{22}, the searches reached the time limit with self-certified lower bounds $d\ge32$, $d\ge31$, $d\ge32$, and $d\ge54$, respectively.

\begin{figure}[t]
\centering
\includegraphics[width=\columnwidth]{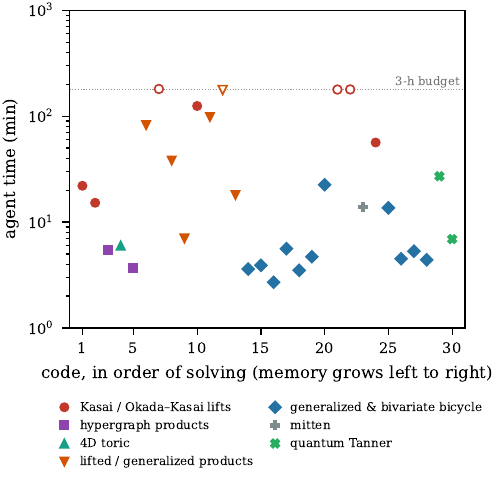}
\caption{Agent running time for every code distance search, in the order the codes were solved (each run sees the memory left by all
earlier ones). Filled symbols: exact result; open symbols:
interval at the end of the budget.}
\label{fig:learning}
\end{figure}

\textit{Learning across codes.}---Figure~\ref{fig:learning} shows the agent time for all runs in solve
order. The first member of a new family is expensive: on the Panteleev--Kalachev \code{6} ($82$~min) the agent
first wrote a search rooted at short chordless polygons. Every later bicycle code except \code{25} then started from the
previous one's programs, forming a chain \code{6}\,$\to$\,\code{14}\,$\to$\,\code{15}\,$\to\dots\to$\,\code{20}\,$\to$\,\code{26}\,$\to$\,\code{27}\,$\to$\,\code{28}
in which each run adapted the search to a new group (cyclic, then two-dimensional translations), a new size (up
to $2592$ qubits) and new distances ($24$--$40$); these runs took $2.7$--$5.6$~min each, except \code{20}
($22.5$~min, $d=40$). The quantum Tanner \code{29} needed a new block-counting method ($27$~min); \code{30}, of the same
kind, reused it ($6.9$~min). There are still several hard cases: on the four codes that ended with intervals the agentic searches ran
out of time at weights $31$--$54$.


\textit{Formal verification.}---An upper bound is supported by an explicit logical-operator witness. A lower bound obtained by a pruned search requires both valid pruning rules and their correct application: an unsound rule or an implementation error can discard a lighter logical operator without being detected. We therefore use a two-step verification procedure in Lean~4~\cite{demoura2021lean4,mathlib2020} (details in the SM).
(i)~\emph{Pruning rules.} Every pruning rule in the agent's final programs is extracted and reviewed by a separate model. Its mathematical justification is then formalized and proved as a Lean lemma.
(ii)~\emph{Verified checkers.} We independently implement the search in Lean and prove a soundness theorem: if the checker returns \texttt{true} at cutoff $W$, no nontrivial logical operator of weight $\le W$ exists, and hence $d>W$. This proof covers both the application of the pruning rules and the completeness of the search. The verified checker is then compiled and run on the input matrices, independently of the agent's C++ implementation. For \code{3}--\code{5}, the distances are proved directly from the code structure. The hypergraph-product cases reduce to the minimum distances of their classical factors, whereas the 4D toric case follows from a parity argument. In Lean, we prove the corresponding theorems, compute the distances of the small classical factors, and verify that the input check matrices coincide exactly with the constructions covered by these proofs.

Running the verified checker to the required cutoff can be computationally expensive, so we distinguish two levels of verification. At \emph{level~1}, a checked direct certificate or an accepting run of a verified checker establishes the full reported lower bound. At \emph{level~2}, the pruning rules are proved, but the checker has accepted only at a smaller cutoff, independently establishing a weaker lower bound; the extension to the reported bound relies on the agent's program. Of the $30$ reported lower bounds, $26$ are at level~1 and four are at level~2 (\code{11}, \code{12}, \code{21}, and \code{22}), with the independently verified bounds listed in Table~\ref{tab:open}. Thus, $25$ of the $26$ exact distance results are supported by level~1 lower-bound certification.

\textit{Discussion.}---Our results suggest that adaptive algorithm design offers a practical route to distance certification for large, structured quantum codes. A language-model agent can develop tailored algorithms in minutes to hours and retain useful analyses and programs for reuse on related codes. The observed advantage is largest for the structured instances studied here with $d\gtrsim30$, and becomes negligible for small instances that a generic search solves in seconds. Our evaluation is limited to one attempt per code with a single language model.

Reliable lower bounds require both sound mathematical arguments and their correct implementation. Here, other language-model agents produced the Lean statements, proofs, and checkers after the search runs. A natural next step is to integrate proof generation and checker execution into the search process, so that bounds are machine-checked before they are reported. The same loop---reformulate, prove the pruning rules, search, and remember---could extend to other certification and optimization tasks, including certifying the fault distance of syndrome-extraction circuits~\cite{webster2026,cheng2026,lee2026qedist} and counting minimum-weight logical operators to inform estimates of logical error rates in the low-noise regime. Conversely, codes with unresolved distances offer benchmarks for future AI systems: exact answers are not available in the literature, upper bounds have efficiently checkable witnesses, and lower bounds admit formal certification. Instances spanning different sizes, distances, and structures can test whether an agent turns structural insight into effective algorithms and independently verifiable results.

\textbf{Acknowledgments} — We thank Harry Zhou and Jong Yeon Lee for their useful comments. H.Y.H. acknowledges the support from the National Natural Science Foundation of China (No. T2650216) and the startup funding from IOP, CAS. S.X.Z. was supported by the National Natural Science Foundation of China (No. 12574546) and the Chinese Academy of Sciences (No. XDB1680201 and No. YSBR-150). The authors acknowledge the use of AI in writing. We note that our benchmark was conducted using QEDist v0.1. 

\textbf{Data and code availability} - The agentic solver, the memory library containing the agent's notes and programs for each code, the input check matrices and results for all 30 codes, and the Lean~4 verification project are publicly available at \url{https://github.com/hongyehu/AgentQED}.

\bibliography{refs}

\end{document}


\title{Supplementary Material}

\author{Hong-Ye Hu}
\thanks{\corrauthors}
\affiliation{Institute of Physics, Chinese Academy of Sciences, Beijing 100190, China}
\author{Shi-Xin Zhang}
\thanks{\corrauthors}
\affiliation{Institute of Physics, Chinese Academy of Sciences, Beijing 100190, China}

\maketitle

\onecolumngrid
\setcounter{secnumdepth}{3}
\renewcommand{\thesection}{\Alph{section}}
\renewcommand{\thesubsection}{\arabic{subsection}}
\renewcommand{\thesubsubsection}{\alph{subsubsection}}
\renewcommand{\thefigure}{S\arabic{figure}}
\renewcommand{\thetable}{S\arabic{table}}
\renewcommand{\theequation}{S\arabic{equation}}

\noindent  Sections~\ref{app:codes}--\ref{app:reform} explain, from the
beginning and with small examples, what the distance of a quantum error correcting code is, why computing it is hard, and why the two ideas
the agent relies on---provable pruning and reformulation---make it fast. Section~\ref{app:rules} lists the lemmas behind the agent's pruning rules and which code uses which.
Sections~\ref{app:harness}--\ref{app:results} document the agent, the benchmark and the results code by code.
Section~\ref{app:checkers} explains, for readers new to proof assistants, what a verified checker is and what the two
certification levels mean; Section~\ref{app:verify} gives the data of the verification, and
Section~\ref{app:limits} the limitations.
Throughout, $\GF=\{0,1\}$ with $1+1=0$, vectors are row vectors, and the \emph{support} of $v\in\GF^n$ is
$\operatorname{supp}v=\{i: v_i=1\}$. The \emph{weight} $\wt(v)=|\operatorname{supp}v|$ counts its ones. We identify a
vector with its support whenever convenient, so that $u+v$ is the symmetric difference of two sets and $u\cdot v$
is the parity of their overlap.

\section{Classical codes and their distance}
\label{app:codes}

\subsection{The repetition code}

Suppose we want to send one bit through a channel that flips each bit independently with a small probability
$p$. The simplest protection is to repeat it: $0\mapsto000$, $1\mapsto111$. If at most one of the three bits is
flipped, a majority vote recovers the message; the failure probability drops from $p$ to $3p^2-2p^3$.

The same code can be described without listing its codewords. A string $x=(x_1,x_2,x_3)$ is a codeword exactly
when it passes two \emph{parity checks}, $x_1+x_2=0$ and $x_2+x_3=0$, i.e.\ when $Hx^{\mathsf T}=0$ for the
\emph{parity-check matrix}
\begin{equation}
H=\begin{pmatrix}1&1&0\\0&1&1\end{pmatrix}.
\end{equation}
If the received string is $y=x+e$ with an error $e$, the \emph{syndrome} $s=Hy^{\mathsf T}=He^{\mathsf T}$ depends
only on the error, not on the message. Here $e=100$ gives $s=(1,0)$, $e=010$ gives $(1,1)$ and $e=001$ gives
$(0,1)$: each single flip has its own syndrome, so it can be identified and undone.

\subsection{Linear codes and the minimum distance}

\begin{definition}[Linear code]
A binary linear code of length $n$ is the null space $C=\ker H=\{x\in\GF^n: Hx^{\mathsf T}=0\}$ of an $m\times n$
parity-check matrix $H$. It has $2^k$ codewords, $k=n-\rank H$. Each row of $H$ is a \emph{check}; the check
\emph{involves} the bits where the row has a one.
\end{definition}

\begin{definition}[Distance]
The Hamming distance between $x,y\in\GF^n$ is the number of positions where they differ, $\wt(x+y)$. The minimum
distance of $C$ is $d=\min\{\wt(x+y): x,y\in C, x\neq y\}$. A code with these parameters is called an $[n,k,d]$
code.
\end{definition}

Because $C$ is closed under addition, $x+y$ is itself a nonzero codeword, so
\begin{equation}
d=\min\{\wt(c): c\in C,\ c\neq0\}.
\label{eq:dmin}
\end{equation}
In words: \emph{the distance is the smallest weight of a nonzero codeword}, i.e.\ the smallest number of
columns of $H$ that add up to zero. The repetition code above is a $[3,1,3]$ code.

\paragraph*{Why $d$ matters.} An error $e$ is undetectable exactly when $He^{\mathsf T}=0$, i.e.\ when $e$ is
itself a nonzero codeword: it turns one codeword into another. By Eq.~\eqref{eq:dmin} every error of weight
$\le d-1$ is therefore detected. Two errors of weight $\le t$ with $2t<d$ always have different syndromes (their sum
has weight $\le 2t<d$ and so is not a codeword), so all errors of weight $\le\lfloor(d-1)/2\rfloor$ can be
corrected. If each bit fails with probability $p$, the decoding failure probability scales as $p^{\lceil d/2\rceil}$:
a larger distance gives an exponentially better code.

\begin{example}[Hamming code]
Take the $3\times7$ matrix whose columns are the binary numbers $1,\dots,7$,
\begin{equation}
H=\begin{pmatrix}0&0&0&1&1&1&1\\0&1&1&0&0&1&1\\1&0&1&0&1&0&1\end{pmatrix}.
\end{equation}
No column is zero, so no single bit is a codeword ($d\ge2$); no two columns are equal, so no two columns sum to zero
($d\ge3$); and columns $1,2,3$ sum to zero, so $1110000$ is a codeword. Hence this is a $[7,4,3]$ code. Notice
the structure of the argument: an \emph{upper bound} from one explicit codeword, and a \emph{lower bound} from a proof that no codeword with smaller weight exists. The same two halves appear in every distance certificate.
\end{example}

\section{Quantum stabilizer codes and the CSS construction}
\label{app:css}

\subsection{Pauli errors}

A qubit can suffer a bit flip $X$ ($|0\rangle\leftrightarrow|1\rangle$), a phase flip $Z$
($|1\rangle\mapsto-|1\rangle$), or both, $Y\propto XZ$. Any error on a qubit is a linear combination of
$I,X,Y,Z$, and a code that corrects these four corrects every error on that qubit. On $n$ qubits we write
$X^{a}=\bigotimes_i X^{a_i}$ and $Z^{b}=\bigotimes_i Z^{b_i}$ for $a,b\in\GF^n$. Since $XZ=-ZX$ on one qubit,
\begin{equation}
X^aZ^b=(-1)^{a\cdot b}\,Z^bX^a ,
\end{equation}
so $X^a$ and $Z^b$ commute exactly when their supports overlap in an even number of qubits.

\subsection{Stabilizer codes}

A stabilizer code is the common $+1$ eigenspace of a group $\mathcal S$ of commuting Pauli operators (with
$-I\notin\mathcal S$)~\cite{gottesman1997}. If $\mathcal S$ has $r$ independent generators, the code space has
dimension $2^{n-r}$, i.e.\ it stores $k=n-r$ logical qubits. Measuring the generators (the \emph{checks}) does not
disturb encoded states, and the outcomes---the syndrome---reveal which generators anticommute with the error.

\subsection{CSS codes}

\begin{definition}[CSS code]
Take binary matrices $H_X$ ($m_X\times n$) and $H_Z$ ($m_Z\times n$). Each row $h$ of $H_X$ gives an X-type
generator $X^{h}$, each row $g$ of $H_Z$ a Z-type generator $Z^{g}$. The generators commute iff every row of
$H_X$ overlaps every row of $H_Z$ evenly:
\begin{equation}
H_XH_Z^{\mathsf T}=0\pmod 2 .
\label{eq:comm}
\end{equation}
The code encodes $k=n-\rank H_X-\rank H_Z$ qubits~\cite{calderbank1996,steane1996}.
\end{definition}

A Z-type error $Z^{e}$ anticommutes with the X-checks that overlap $e$ oddly, so its syndrome is $H_Xe^{\mathsf T}$.
It is undetectable iff $H_Xe^{\mathsf T}=0$. But---unlike the classical case---not every undetectable error is
harmful: if $e$ is a sum of rows of $H_Z$, then $Z^e\in\mathcal S$ acts as the identity on the code space.
This is \emph{degeneracy}.

\begin{definition}[Logical operators and distance]
A Z-type logical operator is $v\in\GF^n$ with
\begin{equation}
H_Xv^{\mathsf T}=0\qquad\text{and}\qquad v\notin\operatorname{rowspace}(H_Z).
\label{eq:logical}
\end{equation}
The Z-distance is $d_Z=\min\wt(v)$ over Z-type logical operators; $d_X$ is defined in the same way with $H_X$ and
$H_Z$ exchanged; the distance is $d=\min(d_X,d_Z)$, and the code is called an $\nkd{n}{k}{d}$ code.
\end{definition}

Equation~\eqref{eq:logical} has two halves, and both matter. The first is the classical condition ``invisible to
the checks''. The second, ``not a stabilizer'', is what makes quantum distance different: the undetectable vectors with the smallest weight are usually stabilizers (rows of $H_Z$), and they must be excluded. Every certificate in this paper
therefore needs a test ``is $v$ in the row space of $H_Z$?'', which is Gaussian elimination over $\GF$.

\begin{example}[The $\nkd{4}{2}{2}$ code]
$H_X=H_Z=(1\,1\,1\,1)$. Then $\ker H_X$ is the set of even-weight vectors, and $\operatorname{rowspace}(H_Z)=\{0000,1111\}$.
The Z-type logical operators are the six weight-2 vectors, so $d_Z=2$, likewise $d_X=2$, and
$k=4-1-1=2$. Note that $1111$ is undetectable but is a stabilizer, not a logical operator.
\end{example}

\begin{example}[The toric code]
\label{ex:toric}
Place qubits on the $n=2L^2$ edges of an $L\times L$ square lattice with periodic boundaries~\cite{kitaev2003}.
Each vertex gives an X-check on its four edges (a \emph{star}), each face a Z-check on its four edges (a
\emph{plaquette}). A star and a plaquette share $0$ or $2$ edges, so Eq.~\eqref{eq:comm} holds. A Z-type error
$e$, viewed as a set of edges, is undetectable iff every vertex touches an even number of its edges, i.e.\ iff $e$ is
a union of closed loops. Sums of plaquettes are exactly the loops that bound a region: the contractible ones. So
the Z-type logical operators are the loops that wind around the torus, and the shortest such loop is a straight line
of $L$ edges: $d_Z=L$. By the same argument on the dual lattice $d_X=L$. Since the product of all stars (and of all
plaquettes) is the identity, $\rank H_X=\rank H_Z=L^2-1$ and $k=2$. The toric code is a $\nkd{2L^2}{2}{L}$ code.
\end{example}

\paragraph*{Low-density parity-check codes.} The codes in this paper are quantum LDPC codes~\cite{breuckmann2021}:
every check involves few qubits (row weight $6$--$19$) and every qubit is involved in few checks (column degree
$2$--$4$, except \code{23}, whose column degrees are $3$ and $6$). They are built with algebraic structure---cyclic shifts, group algebras, products of classical codes,
lifts---which is what makes them good and, as we shall see, what makes their distance computable.

\section{Why computing the distance is hard}
\label{app:hard}

\subsection{Upper bounds are cheap, lower bounds are not}

An upper bound $d\le w$ needs one logical operator of weight $w$; checking Eq.~\eqref{eq:logical} for it takes a
sparse matrix--vector product and one Gaussian elimination. Such operators can be found by sampling (random
information sets~\cite{pryadko2022}), by integer programming, or, as the agent does, by constructing them from the
code's structure. A lower bound $d\ge w+1$, in contrast, is a statement about \emph{all} vectors of weight $\le w$.

\subsection{Brute force}

The number of candidate supports of weight at most $w$ is $\sum_{i\le w}\binom{n}{i}$:
\begin{center}
\begin{tabular}{lrrr}
\toprule
code & $n$ & $w$ & supports of weight $\le w$ \\
\midrule
toric code, $L=10$ & 200 & 9 & $1.2\times10^{15}$\\
bivariate bicycle $\nkd{144}{12}{12}$ & 144 & 11 & $1.0\times10^{16}$\\
\code{14} & 630 & 33 & $1.2\times10^{55}$\\
\code{6} & 1270 & 41 & $2.9\times10^{77}$\\
\code{1} & 16384 & 31 & $5.3\times10^{96}$\\
\code{22} & 28800 & 53 & $5.0\times10^{166}$\\
\bottomrule
\end{tabular}
\end{center}
No computer will enumerate these. Worse, the problem is NP-hard: deciding whether a classical linear code has a
nonzero codeword of weight $\le w$ is NP-complete~\cite{vardy1997}, and the quantum problem is at least as hard
\cite{kapshikar2023}. We should not expect an algorithm that is fast on every code. What we can hope for is an
algorithm that is fast on \emph{this} code.

\subsection{Growing a support along unsatisfied checks}

The standard exhaustive method for sparse codes builds a logical operator one qubit at a time. Start with one qubit
$q$. It makes every X-check that involves $q$ \emph{odd} (unsatisfied). A logical operator containing $q$ has zero
syndrome, so it must contain another qubit of each odd check. Pick one odd check, branch over its other qubits, and
repeat until the syndrome is zero and test whether the support is a stabilizer or the weight budget $w$ is
exhausted.

Why may we assume the operator can be grown this way from a single qubit? Consider a minimum-weight logical $v$
and suppose its support splits into two nonempty parts $A$ and $B$ that share no check. Then each part has zero
syndrome by itself, and $v=A+B$ with $A,B$ undetectable. Since $v$ is not a stabilizer, at least one of $A$, $B$ is
not a stabilizer, so it is a logical operator with smaller weight---a contradiction. So the support of a minimum logical is
connected through the checks, and growing from any of its qubits reaches all of it (this is a special case of
Lemma~\ref{lem:closed} below).

If each check involves $r$ qubits, the tree has at most $r-1$ children per node and depth $w-1$, so there are up to
$n(r-1)^{w-1}$ leaves. For an LDPC code with $r=6$ and $w=31$ that is $n\cdot5^{30}\approx n\cdot10^{21}$. Good
exhaustive solvers~\cite{lee2026qedist} prune most of this tree, but the cost still behaves as
\begin{equation}
T(w)\approx T_0\,b^{\,w},
\label{eq:growth}
\end{equation}
with an effective branching factor $b$ per qubit. For QEDist on the five benchmark codes the node count grows by
$4.5$--$6.4$ per step $\Delta w=2$ ($b\approx2.1$--$2.5$; Fig.~\ref{fig:growth} and Table~\ref{tab:qedist}).
The agent's programs on the open codes show factors per step $\Delta w=2$ from about $3.4$ (\code{22}, cutoff $50\to52$)
and $4.5$--$4.9$ (\code{20}) to $6$--$8$ (\code{10}), $8.4$ (\code{7}, weight $34$ against $32$ on the parts finished) and
$14.8$ (\code{21}, its first, branching search).
Equation~\eqref{eq:growth} explains the ``wall'' near $d\approx30$: with $b=2.5$, each additional pair of qubits
costs six times more, and going from $w=26$ to $w=32$ costs two hundred times more.

Two levers reduce $T(w)$: lowering $T_0$ (prefactor) and lowering $b$. Over thirty weight steps,
reducing $b$ from $3.5$ to $2$ saves a factor $(3.5/2)^{30}\approx2\times10^{7}$. The pruning rules of
Sec.~\ref{app:pruning} act on both; the reformulations of Sec.~\ref{app:reform} change what is
enumerated and can change the problem from exponential to polynomial.

\section{Search trees and provable pruning}
\label{app:pruning}

\subsection{The search tree and its completeness}

We now make the growth search precise, because every pruning rule is a statement about it. Fix a sector (say Z),
a cutoff $W$, and an order on the qubits. A \emph{node} is a pair $(S,B)$ of disjoint qubit sets: $S$ is
selected, $B$ is \emph{banned} (may not be selected below this node). The syndrome of $S$ is
$\sigma(S)=H_X\mathbf 1_S^{\mathsf T}$; a check is \emph{odd} if it meets $S$ oddly.

\begin{quote}
\textsc{Search}$(S,B)$: if $\sigma(S)=0$, report $S$ if it is not in $\operatorname{rowspace}(H_Z)$, and return. If
$|S|=W$, return. Otherwise let $c$ be the first odd check, and let $q_1,\dots,q_t$ be its qubits outside $S\cup B$,
in order. For $j=1,\dots,t$ call \textsc{Search}$(S\cup\{q_j\},\,B\cup\{q_1,\dots,q_{j-1}\})$.
\end{quote}

Roots: for each qubit $r$, call \textsc{Search}$(\{r\},\{q:q<r\})$, so that $r$ is the least qubit of the support.

\begin{lemma}[Completeness]
\label{lem:complete}
Let $v$ be a Z-type logical operator of weight $\le W$ such that no proper nonempty subset of its support has
zero syndrome. Then the search reports a set $S\subseteq\operatorname{supp}v$ with $\sigma(S)=0$, and $S=\operatorname{supp}v$.
\end{lemma}
\begin{proof}
Call a node $(S,B)$ \emph{on the path of $v$} if $S\subseteq\operatorname{supp}v$ and $B\cap\operatorname{supp}v=\emptyset$.
The root whose $r$ is the least qubit of $v$ is on the path. Take a node on the path. If $\sigma(S)=0$, then $S$ is a
nonempty subset of $\operatorname{supp}v$ with zero syndrome, so $S=\operatorname{supp}v$ by assumption, and it is reported
(it is not a stabilizer because $v$ is not). Otherwise $S\subsetneq\operatorname{supp}v$, so $|S|<W$, and the first odd check
$c$ meets $S$ oddly but $v$ evenly; hence $c$ contains a qubit of $\operatorname{supp}v\setminus S$. Such a qubit is not in
$B$; let $q_j$ be the first of them in the order. The child $(S\cup\{q_j\},B\cup\{q_1,\dots,q_{j-1}\})$ is again on
the path, because $q_1,\dots,q_{j-1}\notin\operatorname{supp}v$ by the choice of $j$. The path grows by one qubit per step and
ends after at most $W$ steps.
\end{proof}

Two remarks. First, each support is generated at most once (the banned sets make sibling subtrees disjoint), which
is why the tree is a tree and not a lattice. Second, the hypothesis does not exclude anything: we may take the target to be a minimum-weight logical, and for such an operator no nonempty proper subset has zero syndrome (Lemma~\ref{lem:closed}).

\subsection{What makes a pruning rule sound}

A pruning rule discards a node, and with it the whole subtree below it. To show $d_Z>W$ we do not need to find
\emph{every} logical of weight $\le W$; it suffices that, if any exists, the search finds \emph{one}. So we may fix
in advance a particular target---a logical of minimum weight, put into a normal form---and the rule is
\emph{sound} if it never discards a node on the path of that target. This freedom is the source of all the power,
and also of the main pitfall: all assumptions about the target must hold for \emph{one and the same} operator.
If rule~1 assumes the target has minimum weight, rule~2 that it contains qubit $0$ (by symmetry), and rule~3 that
it is lexicographically smallest, one must show that some operator satisfies all three at once. It does, if the
normal form is chosen as the lexicographic minimum within the symmetry-normalized minimum-weight operators; the
verification in Sec.~\ref{app:verify} proves this composition once in general, with its side conditions.

\subsection{Rule 1: stop at a closed subset}

\begin{lemma}[Closed subsets]
\label{lem:closed}
Let $v$ be a minimum-weight Z-type logical operator and $u\neq0$ with $\operatorname{supp}u\subsetneq\operatorname{supp}v$. Then
$H_Xu^{\mathsf T}\neq0$.
\end{lemma}
\begin{proof}
Suppose $H_Xu^{\mathsf T}=0$. If $u\notin\operatorname{rowspace}(H_Z)$, $u$ is a logical operator with smaller weight than $v$. If
$u\in\operatorname{rowspace}(H_Z)$, then $v+u$ is undetectable and not a stabilizer (else $v=(v+u)+u$ would be one), and
$\wt(v+u)=\wt(v)-\wt(u)<\wt(v)$ since $\operatorname{supp}u\subseteq\operatorname{supp}v$. Either way $v$ was not of minimum weight.
\end{proof}

So a branch whose support has zero syndrome can be closed: either it is the answer, or no minimum logical lies
below it. In the toric code, a branch that has closed a small contractible loop (e.g.\ the four edges of a
plaquette) is abandoned immediately.

\subsection{Rule 2: a minimum logical meets every stabilizer in at most half}

\begin{lemma}[Stabilizer majority]
\label{lem:majority}
Let $v$ be a minimum-weight Z-type logical and $s\in\operatorname{rowspace}(H_Z)$. Then
$|\operatorname{supp}v\cap\operatorname{supp}s|\le\wt(s)/2$.
\end{lemma}
\begin{proof}
$v+s$ has zero syndrome, because $H_Xs^{\mathsf T}=0$ by Eq.~\eqref{eq:comm}, and it is not a stabilizer. Its weight is
$\wt(v)+\wt(s)-2|\operatorname{supp}v\cap\operatorname{supp}s|$, which would be smaller than $\wt(v)$ if the overlap exceeded
$\wt(s)/2$.
\end{proof}

In the toric code this forbids a path from using three edges of one plaquette (a ``detour'' around a face can be
shortcut by the fourth edge). Note that the proof uses Eq.~\eqref{eq:comm} on the input: a rule can be correct as
mathematics and still wrong for a file that violates its hypotheses, which is why the verification re-checks such
facts on every input file (Sec.~\ref{app:verify}).

\subsection{Rule 3: every odd check needs another qubit}

If every qubit is involved in at most $c$ X-checks, adding one qubit changes the parity of at most $c$ checks. A
node with $o$ odd checks therefore needs at least $\lceil o/c\rceil$ more qubits:
\begin{equation}
|S|+\lceil o/c\rceil>W\ \Longrightarrow\ \text{prune}.
\label{eq:count}
\end{equation}
A sharper version uses \emph{disjoint odd cuts}. If $T_1,\dots,T_m$ are sets of qubits (supports of checks, or of sums
of checks) such that $S$ meets each $T_i$ oddly and the sets $T_i\setminus S$ are pairwise disjoint, then any
completion must add a qubit in each $T_i\setminus S$, i.e.\ at least $m$ new qubits. The agent's programs build such
packings greedily and cancel overlaps by adding even checks to a cut, which keeps it odd.

\subsection{Rule 4: parity}

\begin{lemma}[Even weight]
If some rows of $H_X$ partition the qubits (every qubit lies in exactly one of them), every Z-type logical has even
weight.
\end{lemma}
\begin{proof}
The sum of those rows is the all-ones vector $\mathbf1$, so $\wt(v)\equiv\mathbf1\cdot v=\sum_{\text{rows}}h\cdot v=0$
for $v\in\ker H_X$.
\end{proof}

Then excluding weight $\le W$ for even $W$ proves $d\ge W+2$, which halves the number of cutoffs to run. For the
toric code with even $L$ the stars of one checkerboard colour partition the edges, and indeed all its Z-logicals have
even weight; for odd $L$ there is no such partition and $d=L$ is odd. Most codes in this paper have such a
partition (``covering classes'').

\subsection{Rule 5: symmetry}

A permutation $\pi$ of the qubits that maps the row space of $H_X$ to itself and the row space of $H_Z$ to itself
maps logical operators to logical operators of the same weight. If a group $G$ of such permutations has qubit orbits
$O_1,\dots,O_r$, a minimum logical can be moved so that it contains the representative of the first orbit it meets,
and the search needs only $r$ roots (root $i$ bans $O_1\cup\dots\cup O_{i-1}$) instead of $n$. For the codes of this paper
$|G|$ ranges from $32$ to $1296$ and the number of orbits from $2$ to $160$.

\subsection{A toy experiment}

\begin{figure}[h]
\centering
\includegraphics[width=0.5\textwidth]{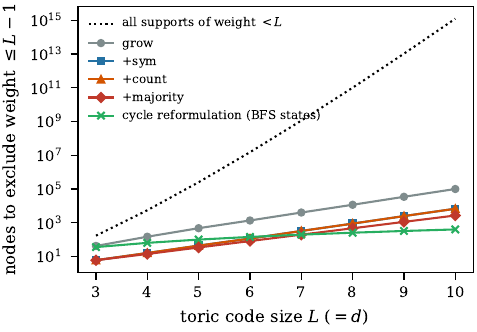}
\caption{Toric code: nodes needed to exclude weight $\le L-1$ for each variant of Table~\ref{tab:toy}, compared with the
number of supports (dotted) and with the cycle reformulation (crosses), whose cost grows only as $4L^2$.}
\label{fig:toy}
\end{figure}

\begin{figure}[h]
\centering
\includegraphics[width=0.62\textwidth]{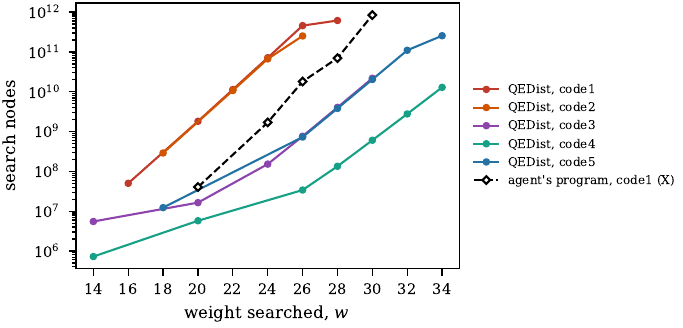}
\caption{Growth of QEDist's search with the cutoff on the five benchmark codes (nodes per step), and the agent's
program on \code{1}. Per step $\Delta w=2$, QEDist's node count grows by $6.3$--$6.4$ (\code{1}), $5.0$--$5.4$ (\code{3}),
$4.5$--$4.7$ (\code{4}) and $5.2$--$5.4$ (\code{5}).}
\label{fig:growth}
\end{figure}

To see what each rule buys, we implemented the search of Lemma~\ref{lem:complete} in Python and asked, for toric codes and four bivariate-bicycle codes of
Ref.~\cite{bravyi2024}, whether a Z-logical of weight $\le d-1$ exists. Each variant adds one rule to the
previous one. Table~\ref{tab:toy} and Fig.~\ref{fig:toy} show the number of nodes visited.

\begin{table}[h]
\caption{Nodes visited to prove that no Z-type logical operator of weight $\le d-1$ exists. ``grow'': growth along
the first odd check, one root per qubit, Rule~1; ``+sym'': one root per orbit of the translation group; ``+count'':
Eq.~\eqref{eq:count}; ``+maj.'': Lemma~\ref{lem:majority}; ``cycles'': the reformulation of
Sec.~\ref{app:reform:cycles} (breadth-first states). Every variant also finds a logical of weight $d$ when run with
cutoff $d$.}
\label{tab:toy}
\begin{ruledtabular}
\begin{tabular}{lrrrrrrr}
code & $\nkd{n}{k}{d}$ & supports $<d$ & grow & +sym & +count & +maj. & cycles\\
\colrule
toric $L=6$  & $\nkd{72}{2}{6}$   & $1.5\times10^{7}$  & 1358 & 115 & 115 & 82 & 144\\
toric $L=8$  & $\nkd{128}{2}{8}$  & $1.0\times10^{11}$ & 11\,575 & 884 & 884 & 468 & 256\\
toric $L=10$ & $\nkd{200}{2}{10}$ & $1.2\times10^{15}$ & 99\,593 & 6741 & 6741 & 2674 & 400\\
bivariate bicycle & $\nkd{72}{12}{6}$    & $1.5\times10^{7}$  & 9138 & 801 & 171 & 168 & --\\
bivariate bicycle & $\nkd{90}{8}{10}$    & $7.9\times10^{11}$ & $2.3\times10^{6}$ & $3.1\times10^{5}$ & 24\,949 & 21\,325 & --\\
bivariate bicycle & $\nkd{108}{8}{10}$   & $4.3\times10^{12}$ & $2.5\times10^{6}$ & $3.1\times10^{5}$ & 21\,351 & 19\,221 & --\\
bivariate bicycle & $\nkd{144}{12}{12}$  & $1.0\times10^{16}$ & $3.7\times10^{7}$ & $5.5\times10^{6}$ & $2.1\times10^{5}$ & $1.8\times10^{5}$ & --\\
\end{tabular}
\end{ruledtabular}
\end{table}

Several lessons can be read off.
\begin{enumerate}
\item Growth along odd checks with Rule~1 is already enormously better than brute force: $10^{5}$ nodes instead of
$10^{15}$ supports for $L=10$. This is the baseline every exhaustive solver starts from.
\item Symmetry saves less than the group order ($|G|=L^2$ or $lm$) would suggest, because the least-qubit rooting already
avoids enumerating a support twice; what symmetry removes is the large trees rooted at low-numbered qubits.
\item The counting bound does nothing for the toric code---a growing path always has exactly two odd checks, and
$\lceil2/2\rceil=1$---but saves a factor $10$--$26$ on bicycle codes, where each qubit is in three checks and a
growing support has many odd checks.
\item The majority rule matters for the toric code (it forbids detours around plaquettes) but adds little once the
counting bound is in place on the bicycle codes.
\item Pruning rules give constant factors that grow with $d$; they do not change the exponential character. The
reformulation in the last column does: for the toric code, it replaces an exponential search by a breadth-first search
of $4L^2$ states. Section~\ref{app:reform} explains why, and how the same idea scales to the codes of the paper.
\end{enumerate}

\section{Reformulation: enumerating smaller objects}
\label{app:reform}

\subsection{Column degree two: logical operators are cycles}
\label{app:reform:cycles}

In the toric code every qubit lies in exactly two X-checks. Draw a graph whose vertices are the X-checks and whose
edges are the qubits (each qubit joins its two checks). Then $H_Xv^{\mathsf T}=0$ says that every vertex has even
degree in the edge set $\operatorname{supp}v$: undetectable supports are \emph{cycles} (unions of closed loops).
Stabilizers are boundaries, and logical operators are cycles with nonzero homology. The logical operator with the smallest weight is the shortest cycle that winds around the torus, and that can be found in polynomial time: run a breadth-first search
from a vertex over the states (vertex, winding in $x$ mod $2$, winding in $y$ mod $2$), and stop at the first return to
the start vertex with nonzero winding. For the $L\times L$ torus this explores $4L^2$ states (last column of
Table~\ref{tab:toy}).

The lesson is general. ``All supports of weight $\le w$'' is the wrong set to enumerate when the structure of the
code tells us that every logical operator contains a much more special object. The agent's main job is to find
that object.

\subsection{Column degree three: the pairing graph and the Moore bound}

Most codes in Table~I of the letter have column degree three: every qubit is in three X-checks. Take a
Z-logical $v$. Each X-check meets $\operatorname{supp}v$ in an even number of qubits, so we can pair up those qubits within
each check. Every qubit of $v$ gets one partner in each of its three checks, so the pairs form a \emph{3-regular graph
$G_v$ on $\wt(v)$ vertices}. If two qubits never share two checks (no 4-cycles in the Tanner graph, true for every
code where the argument is used), $G_v$ has no repeated edges.

A 3-regular graph cannot have large girth (shortest cycle length) unless it is large: around any vertex, a ball of
radius $\lfloor(g-1)/2\rfloor$ is a tree. This gives the Moore bound~\cite{alon2002moore}: a graph of minimum degree
$3$ and girth $g$ has at least
\begin{equation}
M(g)=\begin{cases}1+3\,(2^{r}-1), & g=2r+1,\\ 2\,(2^{r}-1), & g=2r,\end{cases}
\end{equation}
vertices. Hence:
\begin{center}
\begin{tabular}{lrrrrrrrrr}
\toprule
girth $g$ & 3&4&5&6&7&8&9&10&11\\
$M(g)$ & 4&6&10&14&22&30&46&62&94\\
\bottomrule
\end{tabular}
\end{center}
If $\wt(v)\le45<M(9)$, then $G_v$ has a cycle of length at most $8$. A cycle in $G_v$ visits qubits $q_1,\dots,q_\ell$
where consecutive qubits share a check: it is a closed walk in the Tanner graph through at most $\ell$ checks and
$\ell$ qubits, all inside $\operatorname{supp}v$. Choosing the shortest such walk gives a \emph{chordless polygon}. So:

\begin{proposition}
In a code of column degree three without Tanner 4-cycles, every Z-logical of weight $\le45$ contains a chordless
polygon of at most $8$ qubits; every Z-logical of weight $\le61$ contains one of at most $9$ qubits.
\end{proposition}

This changes the search. Instead of one root per qubit, the agent lists all chordless polygons of length
$\le g_{\max}$ up to the symmetry group (for \code{14}, $13\,646$ orbits at cutoff $32$), roots the growth at each of them,
and adds a new rule: a qubit that would create a polygon shorter than the root is forbidden, since the root was
chosen as the shortest. On \code{14} the full search at weight $32$ visited $3.3\times10^{8}$ nodes in $32$~s on 48 cores.
For column degree four (\code{7}) the same argument with a 4-regular graph gives correspondingly larger Moore
numbers, and the agent derived those as well.

\subsection{Slices: cutting along a class of disjoint checks}

The Okada--Kasai codes (\code{1}, \code{2}, \code{10}) have three classes of X-checks, each of
which partitions the qubits. Fix one class and cut the code along it: inside each check of the first class
(``slice'') every qubit belongs to exactly one check of each of the two remaining classes, so the slice is a
bipartite graph with qubits as edges, and the restriction of an undetectable support to a slice is a union of
cycles in it---a tiny version of Sec.~\ref{app:reform:cycles}. The first class only pairs up positions across
slices. The agent's search for \code{1} therefore enumerates pairs of positions and cycles in small graphs, with
breadth-first distance tables as exact lower bounds on how many more edges a partial cycle needs. Two occupied slices
must use identical positions; with three or more, the shortest cycle has length at most $W/3$. These are the
rules that made weight $30$ reachable in $13.5$~min (Fig.~2 of the letter).

\subsection{Proofs without search}

Sometimes the reformulation leaves nothing to enumerate.

\paragraph*{Disjoint cuts.} In the toric code, take the $L$ vertical lines of the dual lattice: each is an X-type
logical $u_j$ (a loop of $L$ edges), and they are pairwise disjoint. A Z-logical $v$ that winds an odd number of times
horizontally anticommutes with each $u_j$, so $u_j\cdot v=1$: it contains at least one qubit of every $u_j$, hence
$\wt(v)\ge L$. A Z-logical that winds evenly horizontally winds oddly vertically and the horizontal lines do the
same job. Thus $d_Z\ge L$ without any search. In general:

\begin{lemma}
If $u_1,\dots,u_m\in\ker H_Z$ have pairwise disjoint supports and $u_i\cdot v=1$ for all $i$, then $\wt(v)\ge m$.
\end{lemma}

For the 4D toric code with $L=6$ (\code{4}) the agent used the 4D version: for each of the six orientations of a
plaquette, the $L^2=36$ fibres over a coordinate two-torus are disjoint, each carries a parity functional, and it
verified by exact linear algebra that every nontrivial logical class has odd parity on all $36$ fibres of some
orientation. Hence $d\ge36$; a coordinate plane gives $d\le36$.

\paragraph*{Products.} For a hypergraph product of classical codes with checks $H_1$ and $H_2$~\cite{tillich2014},
every nontrivial logical restricted to a suitable block projects onto a nonzero codeword of one of the classical
factors (or of their transposes), and the distance equals the smallest of the four classical distances. The agent
recognised \code{3} and \code{5} as products of cyclic codes, proved the projection property for them, and reduced the
lower bound to the minimum weight of a cyclic code of length $63$ (respectively $85$), which it enumerated
($2^6$ and $2^{16}$ codewords up to shift).

\section{Catalogue of the agent's pruning lemmas}
\label{app:rules}

\newtheorem{plemma}{Lemma}
\renewcommand{\theplemma}{P\arabic{plemma}}

The pruning steps in the agent's final programs for the thirty codes rest on a small set of mathematical lemmas. This
section lists them, grouped by what they do, and Table~\ref{tab:rulematrix} shows which code's program uses which.
Statements are given in the simplest form that covers all uses; the exact hypotheses and the Lean theorem that proves
each use are recorded in the verification (Sec.~\ref{app:verify}).

Notation as in Sec.~\ref{app:pruning}: we exclude Z-type logical operators of weight $\le W$; $S$ is the set of
qubits selected at a node of the search, $B$ the banned qubits, $A$ the available ones (neither selected nor banned),
and a check is \emph{odd} if it meets $S$ in an odd number of qubits. The \emph{target} is one fixed logical operator
of minimum weight in a normal form; a rule is sound if it never discards a node whose $S$ lies inside the target and
whose $B$ avoids it. Column degree $c$ means every qubit lies in $c$ X-checks.

\subsection{Facts about the input}

\begin{plemma}[Input facts]
\label{pl:input}
The lemmas below assume facts about the check matrices: $H_XH_Z^{\mathsf T}=0$; no row contains a qubit twice; and,
per family, that the matrices have the claimed product, lift or torus form (row and column weights, a given class of
checks partitions the qubits, a given permutation is a symmetry).
\end{plemma}
These are not proved but \emph{tested} on each input file, by the agent's own scripts and again independently for all
thirty files. This includes $H_XH_Z^{\mathsf T}=0$, on which Lemma~\ref{pl:majority} rests.

\subsection{Choosing the target: normal forms}

\begin{plemma}[Closed subsets; Lemma~\ref{lem:closed}]
\label{pl:closed}
A minimum-weight logical operator contains no proper nonempty subset with zero syndrome. So a node with
$\sigma(S)=0$ is a leaf: either $S$ is the answer or no target lies below it.
\end{plemma}

\begin{plemma}[Stabilizer majority; Lemma~\ref{lem:majority}]
\label{pl:majority}
A minimum-weight logical $v$ meets every stabilizer $s$ in at most $\wt(s)/2$ qubits. If ties are broken by a
secondary order (for example the weight on a fixed subset $H$, or lexicographically), a target that meets $s$ in
exactly $\wt(s)/2$ qubits also satisfies $|v\cap s\cap H|\le|s\cap H|/2$. Used in monotone form: a node is discarded
as soon as $S$ together with the next qubit violates the inequality for some generator.
\end{plemma}

\begin{plemma}[Even weight]
\label{pl:even}
If a class of X-checks partitions the qubits, every Z-type logical has even weight, and excluding weight $\le W$ for
even $W$ gives $d_Z\ge W+2$. Variants: if every undetectable set is a union of even cycles (\code{5}), or if all words
of a slice have a common parity (\code{9}, \code{11}).
\end{plemma}

\begin{plemma}[Symmetry normal form]
\label{pl:sym}
If a group $G$ of qubit permutations preserves both row spaces, the target can be moved by an element of $G$ so that a
chosen feature of it (its least qubit, its least slice, its shortest polygon, its root pattern) is the least
representative of its orbit. The search then enumerates one root per orbit. For cyclic shifts and two-dimensional
torus translations the agent wrote canonical-form routines; the composition of this choice with
Lemmas~\ref{pl:closed}, \ref{pl:majority} and~\ref{pl:shortest} (one target satisfying all at once) is proved in Lean
for the polygon codes, with two hypotheses (a nonempty symmetry set, symmetries acting through a permutation of the
rows) that the formalisation added.
\end{plemma}

\begin{plemma}[Sector exchange]
\label{pl:exchange}
If a qubit permutation $\pi$ maps the row space of $H_X$ onto that of $H_Z$ and vice versa, then $d_X=d_Z$, and only
one sector needs to be searched. For the lifted and bicycle codes $\pi$ is a transposition of the fibre arrays; for the
products and the 4D torus it is a relabelling of cells.
\end{plemma}

\subsection{Completeness of the enumeration}

\begin{plemma}[Growth along an odd check; Lemma~\ref{lem:complete}]
\label{pl:grow}
Branching on the available qubits $q_1,\dots,q_t$ of one odd check, the $j$-th child banning $q_1,\dots,q_{j-1}$,
reaches every target that contains $S$ and avoids $B$, and generates every support at most once.
\end{plemma}

\begin{plemma}[Row-space test]
\label{pl:rowspace}
A set $S$ with zero syndrome is a logical operator iff it is not in the row space of $H_Z$. The programs decide this by
Gaussian elimination, or by a precomputed linear functional (``label'') that vanishes exactly on the stabilizers.
\end{plemma}

\subsection{Lower bounds on the qubits still needed}

\begin{plemma}[Counting bound]
\label{pl:count}
A qubit flips the parity of at most $c$ checks, so a node with $o$ odd checks needs at least $\lceil o/c\rceil$ more
qubits (Eq.~\ref{eq:count}). Refinement (class count): if the checks fall into classes that each partition the qubits,
a new qubit flips at most one check per class, so it needs at least as many qubits as the largest number of odd checks
in one class.
\end{plemma}

\begin{plemma}[Disjoint odd cuts]
\label{pl:cuts}
If $r_1,\dots,r_t$ are sums of checks, each meeting $S$ oddly, and the sets $\operatorname{supp}r_i\cap A$ are pairwise
disjoint, then every completion adds at least $t$ qubits. Adding an even check to a cut keeps it odd and can remove an
overlap (``cleaning''); a cut whose available set has shrunk to one qubit forces that qubit (``peeling'').
\end{plemma}

\begin{plemma}[Weighted covering bounds]
\label{pl:price}
Let $O$ be the odd checks and give each available qubit $q$ a cost. If every completion must meet every check of $O$,
then it costs at least $\sum_{r\in O}\min_{q\in r\cap A}\operatorname{cost}(q)/h(q)$, where $h(q)$ is the number of checks of
$O$ through $q$ (\code{23}). With unit costs and $e$ pairs of odd checks that share an available qubit, at least $|O|-e$
qubits are needed (``clash bound'', \code{24}).
\end{plemma}

\begin{plemma}[Local floors in a slice]
\label{pl:floor}
Inside one cell of a product code, where columns are monomials (one vertex) or binomials (an edge), a set of columns
whose syndrome is a given set $t$ of $n$ vertices has at least $n-\nu$ columns, $\nu$ the matching number of the
binomial edges inside $t$, and at least $\lceil(n+i)/2\rceil$, $i$ the number of vertices of $t$ with no neighbour in
$t$. A nonempty zero-syndrome set has at least two columns; if the cell has no monomial, an odd target is impossible.
Tables of such minima, precomputed exactly for all patterns of up to three edges (``dictionaries'') or hashed by a
rotation-invariant signature, give further floors (\code{8}, \code{9}, \code{11}--\code{13}).
\end{plemma}

\begin{plemma}[Return distance]
\label{pl:bfs}
In a slice whose qubits form a graph, a path of length $\ell$ that must close into a cycle of length at most $L$ through
a given vertex needs graph distance $\le L-\ell$ to it; edges already odd can be counted as free (\code{1}, \code{2}).
\end{plemma}

\subsection{Reformulations: enumerating special objects}

\begin{plemma}[Cycle decomposition in slices]
\label{pl:slices}
If one class of checks partitions the qubits into slices, and inside each slice every qubit lies in exactly two checks
of the other classes, then the restriction of an undetectable support to a slice is an even subgraph, hence a disjoint
union of simple cycles (Veblen). A support occupying exactly two slices uses the same positions in both; one occupying
at least three contains a cycle of length $\le W/3$; no slice holds more than half of it (\code{1}, \code{2}).
\end{plemma}

\begin{plemma}[Pairing graph and Moore bound]
\label{pl:moore}
In a code of column degree $c\ge3$ without Tanner 4-cycles, pairing the qubits of a logical $v$ inside each check makes a
simple graph of minimum degree $c$ on $\wt(v)$ vertices. A graph of girth $g$ and minimum degree $c$ has at least the
Moore number $M_c(g)$ of vertices, so $v$ contains a chordless polygon of the Tanner graph with at most $g_{\max}$ qubits,
the largest $g$ with $M_c(g)\le\wt(v)$.
\end{plemma}

\begin{plemma}[Shortest root]
\label{pl:shortest}
Rooting the search at a shortest chordless polygon of the target, no extension may create a polygon shorter than the
root, and every check meets the target in a number of qubits bounded by the root length. If every check met the target
twice and the girth is large, the support is large: for column degree three, a check meeting the target four or more
times forces $\wt(v)\ge28$, $39$ or $60$ for root lengths $6$, $7$, $8$ (``third hit'', \code{10}).
\end{plemma}

\begin{plemma}[Small cubic graphs]
\label{pl:cage}
Every cubic graph on at most $22$ vertices has a cycle of length at most $6$ (\code{24}). (Sharp: the smallest cubic graph of
girth $7$ has $24$ vertices.)
\end{plemma}

\begin{plemma}[Projection onto a classical factor]
\label{pl:product}
In a hypergraph product, every nontrivial logical operator restricted to a block projects onto a nonzero codeword of a
classical factor or its transpose; hence $d$ is the least of the classical distances (\code{3}, \code{5}).
\end{plemma}

\begin{plemma}[Parities on disjoint fibres]
\label{pl:fibres}
In the 4D toric code, every nontrivial logical class has odd parity on all $L^2$ disjoint fibres of some orientation, so
it meets each of them (\code{4}).
\end{plemma}

\begin{plemma}[Slices with a shared budget]
\label{pl:budget}
If slices partition the qubits, the weight is the sum of the weights in the slices; floors per slice (Lemma~\ref{pl:floor})
add up, and the slices can be merged in order of increasing cost, stopping when the budget $W$ is exceeded (``event
merge''). In a layered code (\code{23}) a word is undetectable iff each of its two projections is, and the cheaper projection
bounds its weight.
\end{plemma}

\begin{plemma}[Pure slices]
\label{pl:pure}
A logical supported on a single slice lies in the kernel of the slice's small check matrix; that kernel is computed
exactly and all its words of weight $\le W$ are enumerated (\code{8}, \code{9}, \code{11}--\code{13}, \code{23}).
\end{plemma}

\subsection{Covers and linear algebra}

\begin{plemma}[Affine kernels with frozen coordinates]
\label{pl:affine}
Once part of a word and its required syndrome on a set $K$ of checks are fixed, the completions inside a set of qubits form
an affine space $a_0+\operatorname{span}B$, computed by elimination and enumerated by a Gray code. If coordinates on which all
of $B$ vanish are already too heavy, the whole coset is discarded.
\end{plemma}

\begin{plemma}[Occupancy]
\label{pl:occupancy}
If every qubit lies in at most two rows of a family $R$ and a word $v$ meets every row of $R$ evenly, then every row it
occupies holds at least two of its qubits, so it occupies at most $\wt(v)-m/2$ rows, $m$ the number of its qubits that lie
in only one row of $R$; if $R$ partitions the qubits, at most $\wt(v)/2$. In a patch structure where an occupied patch holds at least three
qubits, at most $\lfloor W/3\rfloor$ patches are occupied (\code{11}--\code{13}, \code{25}, \code{29}, \code{30}).
\end{plemma}

\begin{plemma}[Covering families]
\label{pl:cover}
If a family of $p$-subsets of $\{1,\dots,N\}$ contains every $k$-subset in some member, then any word that occupies at most
$k$ patches lies inside the qubits of one member, and searching each member's kernel finds it. Variants: covering designs,
residue-class product covers, disjoint information sets, windows of fixed rows (\code{11}--\code{13}, \code{21}, \code{25},
\code{29}, \code{30}).
\end{plemma}

\begin{plemma}[Cycle lemma]
\label{pl:rotation}
For integers $x_0,\dots,x_{m-1}\ge0$ with sum $k$, some rotation has every prefix sum at most its share: there is $r$ with
$x_{r+1}+\dots+x_{r+j}\le kj/m$ for all $j$. With a cyclic symmetry, a target can be translated so that the occupation of
the rows in order never runs ahead of its average (``quota rotation'', \code{7}, \code{25}).
\end{plemma}

\begin{plemma}[Linear labels]
\label{pl:labels}
Assign to each check a vector $\lambda_r\in\GF^{64}$ such that $\sum_{r\ni q}\lambda_r=0$ for every qubit already decided.
Then every completion $X$ satisfies $\sum_{q\in X}\sigma(q)=T$ for a computable target $T$. If $T\neq0$ and no one or two
available qubits sum to $T$, no completion with at most two further qubits exists (\code{7}, valid for a budget of at most
two; a counterexample for three is in Lean).
\end{plemma}

\begin{plemma}[Evaluation-code lemma]
\label{pl:flat}
For at most $15$ points of $\mathbb{F}_{2}^{11}$ there are two affine functions with independent gradients that vanish on
all but at most three of them, the exceptions taking one, two equal, or three distinct values. This lets the
\code{21} search cover all words of small weight by affine planes modulo the shift.
\end{plemma}

\begin{plemma}[Local improvement]
\label{pl:improve}
If adding one or two stabilizer generators to part of a candidate gives a set of the same or lower cost in the normal
form, the candidate is not the target; an equal-cost replacement (``mirror'') constrains every extension in the same
way as the original. Priced trees around each spoke of the root polygon give a further additive bound (\code{22}).
\end{plemma}

\begin{table*}[t]
\footnotesize
\caption{Which lemmas each code's program uses. ``BB'' is
\code{14}--\code{20} and \code{26}--\code{28}, which reuse \code{6}'s program with a new symmetry group. The mathematical content
of every lemma is proved in Lean, except Lemma~\ref{pl:input}, whose facts are tested on each file; the loops and tables
that implement a lemma in the agent's C++ are checked at run time or by review, which is the gap the verified checkers of
Sec.~\ref{app:checkers} close.}
\label{tab:rulematrix}
\setlength{\tabcolsep}{3.2pt}
\begin{ruledtabular}
\begin{tabular}{llccccccccccccccc}
& Lemma & 1,2 & 3,5 & 4 & 6 & 7 & 8,9 & 10 & 11--13 & BB & 21 & 22 & 23 & 24 & 25 & 29,30\\
\colrule
\ref{pl:input} & input facts tested & \checkmark & \checkmark & \checkmark & \checkmark & \checkmark & \checkmark & \checkmark & \checkmark & \checkmark & \checkmark & \checkmark & \checkmark & \checkmark & \checkmark & \checkmark\\
\ref{pl:closed} & closed subsets & \checkmark & & & \checkmark & \checkmark & \checkmark & \checkmark & \checkmark & \checkmark & & \checkmark & \checkmark & \checkmark & & \\
\ref{pl:majority} & stabilizer majority & \checkmark & & & \checkmark & \checkmark & \checkmark & \checkmark & \checkmark & \checkmark & & \checkmark & \checkmark & \checkmark & & \\
\ref{pl:even} & even weight & \checkmark & \checkmark & & \checkmark & \checkmark & \checkmark & \checkmark & \checkmark & \checkmark & \checkmark & \checkmark & & \checkmark & \checkmark & \\
\ref{pl:sym} & symmetry normal form & \checkmark & & & \checkmark & \checkmark & \checkmark & \checkmark & \checkmark & \checkmark & \checkmark & \checkmark & \checkmark & \checkmark & & \\
\ref{pl:exchange} & sector exchange & & \checkmark & \checkmark & \checkmark & \checkmark & \checkmark & & \checkmark & \checkmark & \checkmark & & & & & \\
\ref{pl:grow} & growth along an odd check & \checkmark & & & \checkmark & \checkmark & \checkmark & \checkmark & \checkmark & \checkmark & & \checkmark & \checkmark & \checkmark & & \\
\ref{pl:rowspace} & row-space test & \checkmark & & & \checkmark & \checkmark & \checkmark & \checkmark & \checkmark & \checkmark & \checkmark & \checkmark & \checkmark & \checkmark & \checkmark & \checkmark\\
\ref{pl:count} & counting bound & \checkmark & & & \checkmark & \checkmark & & \checkmark & & \checkmark & & \checkmark & \checkmark & \checkmark & & \\
\ref{pl:cuts} & disjoint odd cuts & & & & \checkmark & \checkmark & & \checkmark & & \checkmark & & \checkmark & & \checkmark & & \\
\ref{pl:price} & weighted covering bounds & & & & & & & & & & & & \checkmark & \checkmark & & \\
\ref{pl:floor} & local floors in a slice & & & & & & \checkmark & & \checkmark & & & & & & & \\
\ref{pl:bfs} & return distance & \checkmark & & & & & & & & & & & & & & \\
\ref{pl:slices} & cycle decomposition in slices & \checkmark & & & & & & & & & & & & & & \\
\ref{pl:moore} & pairing graph, Moore bound & & & & \checkmark & \checkmark & & \checkmark & & \checkmark & & \checkmark & & \checkmark & & \\
\ref{pl:shortest} & shortest root, third hit & & & & \checkmark & \checkmark & & \checkmark & & \checkmark & & \checkmark & & \checkmark & & \\
\ref{pl:cage} & small cubic graphs & & & & & & & & & & & & & \checkmark & & \\
\ref{pl:product} & projection onto a factor & & \checkmark & & & & & & & & & & & & & \\
\ref{pl:fibres} & parities on disjoint fibres & & & \checkmark & & & & & & & & & & & & \\
\ref{pl:budget} & slices with a shared budget & & & & & & \checkmark & & \checkmark & & & & \checkmark & & & \\
\ref{pl:pure} & pure slices & & & & & & \checkmark & & \checkmark & & & & \checkmark & & & \\
\ref{pl:affine} & affine kernels & & & & & & \checkmark & & \checkmark & & \checkmark & & & & \checkmark & \checkmark\\
\ref{pl:occupancy} & occupancy & & & & & & & & \checkmark & & & & & & \checkmark & \checkmark\\
\ref{pl:cover} & covering families & & & & & & & & \checkmark & & \checkmark & & & & \checkmark & \checkmark\\
\ref{pl:rotation} & cycle lemma & & & & & \checkmark & & & & & & & & & \checkmark & \\
\ref{pl:labels} & linear labels & & & & & \checkmark & & & & & & & & & & \\
\ref{pl:flat} & evaluation-code lemma & & & & & & & & & & \checkmark & & & & & \\
\ref{pl:improve} & local improvement & & & & & & & & & & & \checkmark & & & & \\
\end{tabular}
\end{ruledtabular}
\end{table*}

Three observations. First, the general-purpose lemmas (Lemmas~\ref{pl:closed}--\ref{pl:count}) appear in almost every
search, but alone they are the ``elementary'' checker of Sec.~\ref{app:verify} that would need thousands of hours on
\code{8}. Second, every code family has at least one lemma used by no other family: the Moore and shortest-root lemmas
for the column-degree-three codes, the floors and pure slices for the lifted products, the covers for the quantum Tanner
codes, the evaluation-code lemma for \code{21}. These are the lemmas that carry the speed. Third, the codes that were solved
fastest from memory (BB) used no new lemma at all; the agent changed only the symmetry routine and the cutoff.

\section{The agent and the harness}
\label{app:harness}

\paragraph*{Model and tools.} The agent is \texttt{gpt-6.2-astra} at extra-high reasoning effort, driven by its
command-line client. It has three tools---\texttt{run} (a shell command, up to the per-call timeout),
\texttt{write\_file} and \texttt{read\_file}---which act inside a jailed working directory on the compute host.
Available: Python with numerical and graph libraries, g++ with OpenMP, and a small utility kit (exact ranks and
parameters, structure and symmetry reports, witness verification, quotient codes). The kit contains no search. Its
programs may use $48$ cores.

\paragraph*{Instructions.} The prompt states the problem, the published bounds (if any), the library index, and
the phases of Fig.~1 of the letter, with the advice to reformulate first, to prune only with provable counting
arguments written as one-line comments, and to measure the growth factor before committing to a cutoff. It forbids existing distance software
(QEDist is not installed in the sandbox; every command is logged and screened for forbidden patterns, and none was
flagged). It asks the agent to leave an answer file (bounds, witness, method), a report on the code's structure, a
script that re-checks its claimed bounds, and a memory note. 

\paragraph*{Budgets and timing.} Benchmark codes: $60$~min. Open codes: $3$~h; Table~I of the letter reports the result at the end of this
budget. For \code{7}, a supplementary computation (same prompt plus the earlier bounds and files; $3$~h) completed
weight $32$ and raised the lower bound from $32$ to $34$, the published value. Time is the model's thinking time plus
the run time of its commands on the compute host, measured by the harness; SSH transit, client start-up and the
post-run checks are excluded. One attempt per code.

\paragraph*{Post-run checks.} The harness verifies each reported operator ($H_Xv^{\mathsf T}=0$ and
$v\notin\operatorname{rowspace}(H_Z)$, or the X analogue) on the original matrices, and re-runs the claimed exclusion.
A lower bound that passes these checks is called \emph{self-certified}.

\paragraph*{Memory library.} Each run may write a memory note (at most 60 lines, with fixed headings:
how to recognise the family, what worked, measurements, what did not work, how to run the tools, limits) and
leave the tools it wrote. The harness files them as a numbered entry; entries are never edited, and the library is
frozen after each code. A run never receives entries learned on the same matrices. If a run fails the post-run checks,
its programs are dropped and its note kept with a warning. The first entry comes from a pilot run on the published
$\nk{16384}{4142}$ Okada--Kasai code~\cite{okada2026affine,lee2026design}; all later notes were written by the agent. Because
\code{1} and \code{2} are new instances of the same construction, this entry applied to them directly, so their times
are those of a warm start.

\paragraph*{Lineage of methods.} The notes record where each method came from. The polygon search was written on
\code{6} and passed along \code{6}$\to$\code{14}$\to$\code{15}$\to$\code{16}$\to$\code{17}$\to$\code{18}$\to$\code{19}$\to$\code{20}$\to$\code{26}$\to$\code{27}$\to$\code{28},
each run adapting the previous one (from cyclic to two-dimensional translations, to data-derived tori, to new sizes);
\code{24} adapted the polygon and parity-cut ideas of \code{18}; \code{25} reused only \code{14}'s upper-bound and control
programs, and replaced its polygon search (made for column degree three) by a new one; \code{10} the degree-four version of
\code{7}; \code{30} the block-counting solver written on \code{29}; \code{5} the product argument of \code{3}; \code{1} and \code{2} the
slice search of the pilot run.

\section{The benchmark against QEDist}
\label{app:bench}

\paragraph*{Settings.} QEDist~\cite{lee2026qedist} version 0.1, $48$ workers on the same
host, symmetry declared, no logical operator supplied, a ladder of increasing cutoffs, and a 4-h wall-clock cap per
code. Every step's wall time, search CPU time and node count were recorded (Table~\ref{tab:qedist}). 

\begin{table}[h]
\caption{QEDist on the benchmark codes: per step, the largest weight searched $w$, nodes, search CPU time summed over
workers, and wall time of the step. $^{\ast}$: step stopped by the cap. Agent's program on \code{1} for comparison
(from its memory note; X sector, 48 threads; nodes are not comparable between programs).}
\label{tab:qedist}
\begin{ruledtabular}
\begin{tabular}{lrrrr|lrrrr}
code & $w$ & nodes & CPU (s) & wall (s) & code & $w$ & nodes & CPU (s) & wall (s)\\
\colrule
\code{1} & 22 & $1.14\times10^{10}$ & 5104 & 334   & \code{4} & 28 & $1.34\times10^{8}$ & 345 & 90\\
      & 24 & $7.15\times10^{10}$ & 33\,014 & 1006 &     & 30 & $6.05\times10^{8}$ & 1646 & 108\\
      & 26 & $4.58\times10^{11}$ & 219\,935 & 5700 &    & 32 & $2.77\times10^{9}$ & 7766 & 254\\
      & 28$^{\ast}$ & $6.15\times10^{11}$ & 302\,240 & 6492 & & 34 & $1.29\times10^{10}$ & 37\,203 & 972\\
\code{2} & 22 & $1.07\times10^{10}$ & 6839 & 1759 & \code{5} & 28 & $3.81\times10^{9}$ & 4302 & 444\\
      & 24 & $6.69\times10^{10}$ & 43\,669 & 2546 &    & 30 & $2.03\times10^{10}$ & 25\,072 & 855\\
      & 26$^{\ast}$ & $2.52\times10^{11}$ & 170\,985 & 5329 & & 32 & $1.10\times10^{11}$ & 147\,734 & 3658\\
\code{3} & 26 & $7.62\times10^{8}$ & 710 & 60 &          & 34$^{\ast}$ & $2.55\times10^{11}$ & 371\,588 & 7953\\
      & 28 & $4.04\times10^{9}$ & 4197 & 140 & agent, \code{1} & 26 & $1.80\times10^{10}$ & -- & 8.2 \\
      & 30 & $2.18\times10^{10}$ & 25\,109 & 646 &        & 28 & $6.98\times10^{10}$ & -- & 32.4 \\
      &    & & & & & 30 & $8.42\times10^{11}$ & -- & 405.6 \\
\end{tabular}
\end{ruledtabular}
\end{table}

\paragraph*{Fairness.} Both sides used $48$ cores of the same host; timings vary between runs. Across the codes and
steps compared, the agent's speedup ranges from $3\times$ to $275\times$. QEDist was given
the code's symmetry; it was not given a witness, so its upper bound is its own. The agent's time includes its
thinking, QEDist's excludes its one-off compile. The agent had a memory: \code{1} and \code{2} started from the pilot run's
programs, and \code{5} from \code{3}'s. We have not tuned
QEDist per code that could shorten its times.

\section{Results code by code}
\label{app:results}

\paragraph*{Benchmark codes.} \code{1} and \code{2}: Okada--Kasai affine-coset lifts with circulant sizes $32$ and $64$
(new instances of the construction of Ref.~\cite{okada2026affine,lee2026design}); upper bound a lifted $2\times2\times2$ box of
weight $32$; lower bound the slice search through weight $30$ in both sectors (about $8.5\times10^{11}$ nodes per sector
on \code{1}) plus even weight. \code{3}, \code{5}: hypergraph products of the cyclic codes generated by $1+x+x^{6}$
($n=63$) and $1+x+x^{16}$ ($n=85$), $d=32$ and $40$ by the product theorem~\cite{tillich2014}. \code{4}: 4D toric code,
$L=6$, $d=L^2=36$~\cite{dennis2002}. Reference distances were hidden from the agent.

\paragraph*{Open codes.} Table~I of the letter gives the results. Short notes on the methods (from the agent's
own final report and memory notes):
\begin{itemize}
\item \code{6} (Panteleev--Kalachev B3): chordless-polygon search, completed through weight $40$ ($1.1\times10^{10}$
nodes at the last step, $26$~min on 48 cores); every logical has even weight.
\item \code{7} (Kasai pair-partition extension, column degree four): polygon search, then a quota search; weight-48 operator
found by searching tubes along short vectors of a lattice derived from the check offsets (published: $70$).
The certified lower bound is $32$, from the $3$-h run; a supplementary computation reached $34$, the published
value, but that bound was not machine-checked.
\item \code{8}, \code{9}, \code{11}--\code{13} (lifted products of Ref.~\cite{lee2026ls}): slices with a shared weight budget
built on the product structure; \code{9} and \code{13} reused the slice method of \code{8} and \code{12}.
\item \code{10} (Okada--Kasai lift): polygon search adapted to column degree three with the Moore bound, plus a
``third-hit'' rule (a check meeting the support three times forces many distinct qubits at high girth).
\item \code{14}--\code{20}, \code{26}--\code{28} (generalized and bivariate bicycle): polygon search with translation symmetry and
disjoint odd cuts; operators of the published weight constructed from polynomial identities or found by the
search itself.
\item \code{25} (generalized bicycle A1, column degree five): a fixed sequence of empty or possibly occupied checks, with the kernel
shortened at each empty one and the small remaining kernel listed in full; the number of occupied checks in every prefix is bounded by
a quota after a suitable rotation.
\item \code{21}, \code{22}, \code{24} (Kasai and Okada--Kasai lifts): polygon and parity-cut searches; on \code{21} and \code{22} the
weight-$32$ and weight-$54$ searches did not finish.
\item \code{23} (mitten code): product slices (ideas of \code{8} and \code{9}).
\item \code{29}, \code{30} (quantum Tanner codes): block counting over the local codes, written on \code{29} and reused on \code{30}.
\end{itemize}

\section{How a lower bound is machine-checked}
\label{app:checkers}

This section explains, for readers who have not used a proof assistant, what it means that a lower bound in this
paper is ``machine-checked'' (level~1) or ``rules machine-checked, implementation validated to weight $W'$''
(level~2). The data are in Sec.~\ref{app:verify}.

\subsection{The problem: a null result from a program}

An upper bound $d\le w$ is a vector: anyone can multiply it by $H_X$, check that the syndrome vanishes, check that it is
not a stabilizer, and count its ones. A lower bound $d>W$ is a statement about all $\sum_{j\le W}\binom{n}{j}$ supports,
far too many to list (Sec.~\ref{app:hard}). What the agent delivers is a program that searched a pruned tree and
printed ``nothing found''. That is a null result, and a physicist knows how to distrust one: it is only as good as the
instrument. Calibration can test the instrument where the answer is known, but not at the claimed weight. The question
that matters is whether the instrument has a blind spot.
\begin{itemize}
\item \emph{Does the instrument have a blind spot?} A false pruning rule, a rule applied outside its hypotheses, or an
ordinary bug (an index off by one, a 64-bit mask that overflows at large weight, two threads writing the same table)
removes part of the tree silently. The output is the same ``nothing found''.
\end{itemize}
The verification answers this question with mathematics instead of further tests.

\subsection{A short introduction to Lean}
\label{app:lean}

Lean~4~\cite{demoura2021lean4} is two things in one: a programming language, like Python or C++, and a proof checker.
The same file can contain a \emph{program}, which is run on data, and a \emph{theorem about that program}, whose proof is
checked. Lean's small \emph{kernel} checks every step of a proof down to the axioms; there is no ``it is easy to see''. The
kernel is a referee who reads every line, never tires, and accepts nothing on authority. The mathematics library
Mathlib~\cite{mathlib2020} supplies linear algebra and combinatorics.

\paragraph*{Why a program can be the subject of a theorem.} A Lean function without side effects \emph{is} a mathematical
function: it always gives the same output for the same input, its natural numbers (\texttt{Nat}) do not overflow, and Lean ordinarily insists
that it terminates. So one can state and prove things about its values, as one does for $f(x)=x^2$. Lean cannot do this
for the agent's C++, which to Lean is just text. (Tools for verifying C++ exist; we did not use them.)

\paragraph*{The smallest example.} Take a classical code given by a list \texttt{H} of checks, each a list of bits. The
search of Sec.~\ref{app:pruning}, reduced to its first rule, looks for a codeword that contains a set \texttt{S} and at most
\texttt{k} further bits. If no check is odd, \texttt{S} is a codeword: return \texttt{false} (``found something''). If a check is
odd and the budget is used up, return \texttt{true} (``nothing here''). Otherwise some bit of the odd check must be added, so try all of
them:
\begin{lstlisting}
def search (H : List (List ℕ)) : ℕ → Finset ℕ → Bool
  | 0,     S => (H.find? (isOdd S)).isSome
  | k + 1, S =>
    match H.find? (isOdd S) with
    | none   => false
    | some r => r.all fun q => q ∈ S || search H k (insert q S)
\end{lstlisting}
A second function, \texttt{checkAll H n W}, starts \texttt{search} with budget $W-1$ from each single bit. The theorem about the program
is
\begin{lstlisting}
theorem search_sound (H) (v : Finset ℕ) (hv : ∀ r ∈ H, isOdd v r = false) :
  ∀ k S, S ⊆ v → search H k S = true → S.card + k < v.card
\end{lstlisting}
In words: if the program returns \texttt{true} on $(S,k)$, every codeword $v\supseteq S$ has more than $|S|+k$ bits. The
program itself, \texttt{search}, appears inside the statement.

\paragraph*{The proof follows the program.} Induction on $k$. Suppose \texttt{search H (k+1) S = true} and let $v$ be a codeword
containing $S$.
\begin{enumerate}
\item By the program's definition, it found a check $r$ that $S$ meets oddly (had it found none, it would have returned
\texttt{false}) and got \texttt{true} for \emph{every} $q\in r$ outside $S$.
\item \emph{The pruning rule, a lemma about sets}: since $v$ is even on $r$ and $S$ is odd, some $q\in r$ lies in $v$ but not in $S$.
\item This $q$ is in $r$, so \emph{the program did try it}, and \texttt{search H k (insert q S) = true}.
\item By the induction hypothesis $|S|+1+k<|v|$. $\square$
\end{enumerate}
Step~2 is mathematics about codes. Step~3 is about the \emph{code of the program}: Lean unfolds the definition of
\texttt{search} and sees that it tries every bit of $r$. 

\paragraph*{What a bug does.} Change \texttt{r.all} to \texttt{r.tail.all}, so that the first bit of each check is forgotten. The program still
compiles, runs and passes most tests:
\begin{center}\small
\begin{tabular}{lccc}
\hline\hline
 & $W$ & correct program & program with the bug\\
\hline
$[7,4,3]$ Hamming code & 2, 3 & \texttt{true}, \texttt{false} & \texttt{true}, \texttt{false}\\
ring of 12 bits, $d=12$ & 11, 12 & \texttt{true}, \texttt{false} & \texttt{true}, \texttt{false}\\
$[3,1,3]$ repetition code & 2, 3 & \texttt{true}, \texttt{false} & \texttt{true}, \texttt{true} (wrong)\\
\hline
Lean accepts the proof & & yes & \textbf{no}\\
\hline\hline
\end{tabular}
\end{center}
(Last code: checks $\{1,2\}$ and $\{0,2\}$ on bits $0,1,2$.) Lean stops at step~3 with the message that it knows
$q\in\texttt{r}$ but needs $q\in\texttt{r.tail}$. Testing can miss a bug; the proof cannot be completed with it.

\paragraph*{Proof, run, bound.} The theorem is an \emph{if--then} statement for every code and every $W$. It does not say
whether the program returns \texttt{true} on a given code; for that the program has to be run. The analogy is the
theorem ``if $n$ has no divisor between $2$ and $\sqrt n$, then $n$ is prime'': it is proved once, but to conclude that a particular $n$ is prime
one must still try the divisors. So
\begin{equation}
\begin{gathered}
\text{proof (\texttt{true} implies no codeword of weight $\le W$)}\\
{}+\text{run (the program returned \texttt{true} on this code)}\\
{}=\text{lower bound } d\ge W+1 .
\end{gathered}
\label{eq:proofrun}
\end{equation}
What is run is the program, compiled to an ordinary executable; the proof has done its work before. The executable
performs a search just as the agent's C++ does, but the program it was compiled from has a theorem attached.

\paragraph*{What acceptance by Lean does and does not mean.} Lean certifies the theorems that were written down, as
stated. A program without a theorem is certified for almost nothing: the buggy \texttt{search} above is a valid Lean program.
Nor does Lean judge whether a statement means what we want; whether the definition of ``logical operator'' is the right
one is a question for a human reader. The gain is that only the definitions and the final statement need to
be read, not the thousands of lines of proof. Two further things can go wrong. A proof can contain the
placeholder \texttt{sorry}, which marks a gap; and a proof can use an extra axiom. We checked every file used here for
both: there is no \texttt{sorry}, and the soundness theorems of the checkers use only the three standard axioms of ordinary
mathematics (\texttt{propext}, \texttt{Classical.choice}, \texttt{Quot.sound}). The certificates of \code{3}--\code{5} use in addition
one named axiom per compiled check (Lean's \texttt{native\_decide}), each stating that a Boolean computed by compiled Lean code is
\texttt{true}: these checks compare the input file with the product or torus model.

\subsection{Why proving the rules is not enough}

Proving every pruning rule (Sec.~\ref{app:rules}) shows that the laws the instrument relies on are true. It says
nothing about the instrument itself, a few hundred to a few thousand lines of C++ per code, written by the agent for speed. In
the language of the example: step~2 is proved, step~3 is not. So we never prove the C++ correct. The search is written a second
time, in Lean, and that second program is proved correct.

\subsection{A verified checker}

A verified checker for a method has three parts.
\begin{enumerate}
\item A Lean function \texttt{checkInput}$(f)$ that reads the code file $f$ and returns \texttt{true} or \texttt{false}.
It tests every fact about the input that the method needs: $H_XH_Z^{\mathsf T}=0$, the claimed partition of the qubits,
that the claimed permutation is a symmetry, and so on (Lemma~\ref{pl:input}).
\item A Lean function \texttt{checkJob}$(f,W,j)$ that runs part $j$ of the search (for instance, all supports grown
from root $j$) and returns \texttt{true} if it found no logical operator of weight $\le W$ there. The number of jobs
$N(f,W)$ is also computed in Lean.
\item A theorem, proved once, about these functions:
\begin{equation}
\begin{gathered}
\mathtt{checkInput}(f)=\mathtt{true}\quad\text{and}\quad \mathtt{checkJob}(f,W,j)=\mathtt{true}\ \text{for all } j<N(f,W)\\
\Longrightarrow\quad \text{every logical operator of the code in file } f \text{ has weight }>W .
\end{gathered}
\label{eq:soundness}
\end{equation}
\end{enumerate}
The theorem is about the \emph{functions}, for every file $f$ and every $W$; it does not know the answer for any code.
For \code{21}, for instance, it reads
\begin{quote}\small
\texttt{theorem check21\_sound (f : CodeFile) (W : $\mathbb N$) (sec : Sec) (hW : W $\le$ 28)}\\
\texttt{\ \ (hin : checkInput f sec = true)}\\
\texttt{\ \ (hjobs : $\forall$ j, j < numJobs f W sec $\to$ checkJob f W sec j = true) :}\\
\texttt{\ \ $\forall$ v, (Sector.ofChecks (checks f sec) (stabs f sec) \_).IsLogical v $\to$ W < wt v}
\end{quote}
Then the computation: the same Lean functions are compiled to machine code and run on the actual file, job by job, on many
processes. If every job returns \texttt{true}, the hypothesis of Eq.~\eqref{eq:soundness} holds, and the theorem gives the
bound for that file. The proof is like the error analysis of a numerical method, done once for the algorithm; the run
supplies the numbers.

\paragraph*{Why \texttt{checkInput} can be trusted.} In the same way as \texttt{search}: there is a theorem about it. For
the polygon checker, for instance, it says that \texttt{checkInput}$(f)=\mathtt{true}$ implies a list of mathematical facts (every qubit
lies in exactly three checks, no two qubits share two checks, the claimed shift maps rows to rows, \dots), and the soundness
proof uses only these facts. If a test were too weak to imply its fact, the proof of Eq.~\eqref{eq:soundness} would not go through. The
function that \emph{finds} the symmetry needs no proof, because what it returns is tested: to prove that a test is right is much easier
than to prove that a guess is.

\paragraph*{A small example.} For the plain growth search of Sec.~\ref{app:pruning}, \texttt{checkJob}$(f,W,j)$ would be
the pseudo-code \textsc{Search} started at root $j$ (the toy program of Sec.~\ref{app:lean} is this without banned qubits and stabilizers), and the soundness theorem is Lemma~\ref{lem:complete} together with
Lemma~\ref{lem:closed}. The checkers used for the paper are the same idea with the agent's stronger rules built in, each
rule entering the soundness proof through its lemma of Sec.~\ref{app:rules}.

\paragraph*{Why a wrong ``true'' is impossible but a wrong ``false'' is not.} If the checker has a bug that could produce a wrong \texttt{true}, the proof of
Eq.~\eqref{eq:soundness} cannot be completed and Lean refuses it. What can still go wrong is harmless for soundness: a job returns
\texttt{false} (the checker is too weak, or a logical really exists, and we look at it), or a job never ends. This
asymmetry allows a useful trick. The checker may ask an \emph{untrusted} copy of the agent's code for advice---which odd
cut to use, in which order to branch---and verify the advice before using it, as a referee checks a proposed solution
instead of finding one. Bad advice costs time, never correctness: the theorem for the polygon growth (\texttt{grow\_sound}) is stated for
\emph{every} possible adviser. This is also where Lean functions that the kernel cannot reason about (\texttt{partial}) occur in our
checkers, and only there. The checker files contain none of the constructs (\texttt{implemented\_by}, \texttt{extern}, \texttt{unsafe}) that would let the
executed code differ from the proved definition. The trusted base is the Lean kernel and compiler, together with the
axioms named above.

\paragraph*{Why the checker is slower.} Lean code is written for proofs, not speed: persistent data structures, no
vector instructions, and only those pruning rules whose proofs have been built into the soundness theorem. The measured
cost is between $3$ and $200$ times the agent's CPU time where the agent's run takes more than a minute, and up to thousands
of times on runs of about a second; Sec.~\ref{app:verify} measures it code by code. The same comparison also measures
what the agent's rules buy, since a checker without them does far more work to reach the same weight.

\begin{figure}[h]
\centering
\begin{tikzpicture}[font=\small, >=Stealth,
  b/.style={draw, rounded corners=2pt, align=center, inner sep=3pt, text width=3.6cm, minimum height=1.0cm},
  t/.style={b, fill=green!7}, u/.style={b, fill=red!6}]
\node[u] (rules) at (0,0) {pruning rules\\(agent's comments)};
\node[u] (cpp) at (0,-1.7) {agent's C++ search\\(fast, not proved)};
\node[u] (claim) at (0,-3.4) {``nothing of weight $\le W$''\\self-certified};
\node[t] (lem) at (5.2,0) {Lean lemmas\\(App.~\ref{app:rules})};
\node[t] (chk) at (5.2,-1.7) {checker: Lean functions\\+ soundness theorem};
\node[t] (run) at (5.2,-3.4) {all $N(f,W)$ jobs \texttt{true}\\$\Rightarrow$ $d>W$ (level 1)};
\node[b, fill=blue!6, text width=4.4cm] (cmp) at (10.6,-1.7) {compare job by job,\\node counts included,\\for all $W\le W'$ (level 2)};
\draw[->] (rules) -- (cpp); \draw[->] (cpp) -- (claim);
\draw[->] (rules) -- node[above]{proved} (lem);
\draw[->] (lem) -- (chk); \draw[->] (chk) -- node[right]{run} (run);
\draw[->, dashed] (cpp.north east) to[bend left=12] node[above, font=\footnotesize]{advice (untrusted)} (chk.north west);
\draw[<->] (chk) -- (cmp);
\draw[<->] (cpp.east) -- (2.45,-1.7) -- (2.45,-4.25) -- (10.6,-4.25) -- (cmp.south);
\end{tikzpicture}
\caption{Two routes to a lower bound. Left: the agent's own search, fast and self-certified. Middle: the rules are
proved as lemmas, the search is written again in Lean with a proof that ``all jobs true'' implies the bound, and the
result is machine-checked when the checker is run at the claimed weight. Right: where that run is too expensive, the
two programs are compared at every weight up to $W'$.}
\label{fig:checker}
\end{figure}
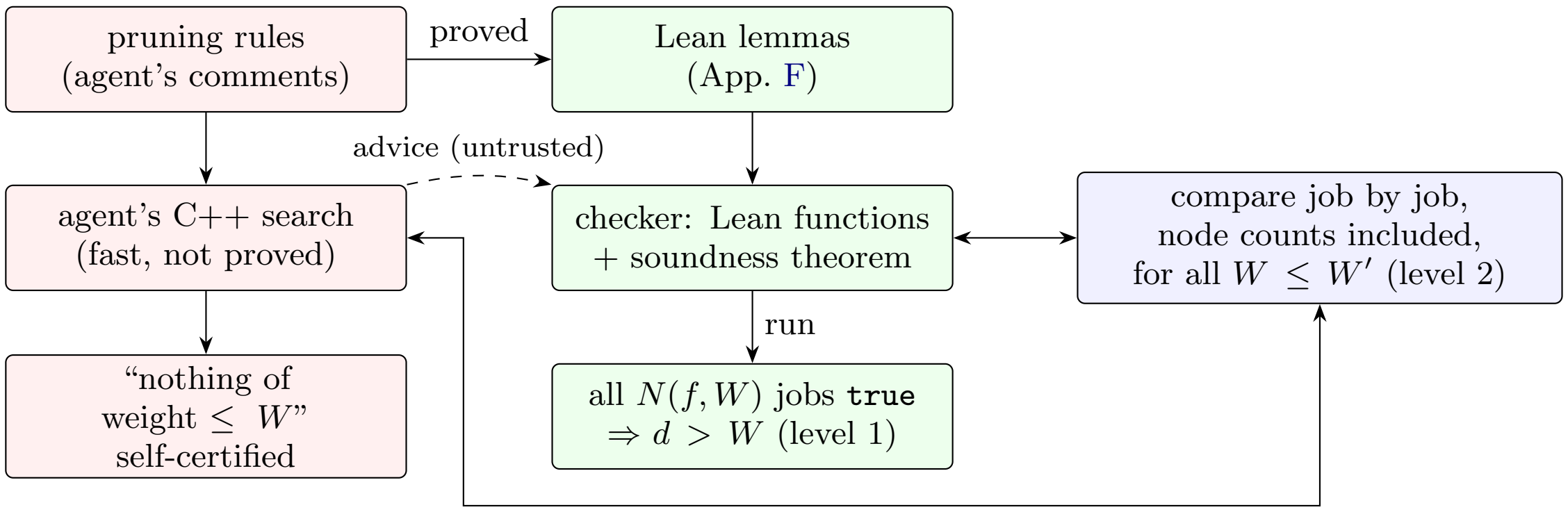

\subsection{Level 1: machine-checked}

Level~1 is Eq.~\eqref{eq:proofrun} for a quantum code at the claimed weight: \emph{Lean's proof plus the run of the Lean program}. To
count, it needs four things.
\begin{enumerate}
\item \emph{The weight reaches the claim.} For $d=34$ the run must be at $W=33$, or at $W=32$ when it is also proved that all
zero-syndrome operators have even weight.
\item \emph{Both sectors.} Either both are run, or one is run and a sector exchange, proved in Lean and tested on the file,
carries the result to the other.
\item \emph{The input passes.} \texttt{checkInput} returned \texttt{true} on the actual file.
\item \emph{Every job returned \texttt{true}.} One missing or false job and there is no bound.
\end{enumerate}
\emph{Example, \code{14}.} All zero-syndrome weights are even, because every qubit lies in three checks. At $W=32$ the checker
ran $1452$ jobs per sector, all \texttt{true}, in $13$ and $14$~min on $24$ processes. Hence $d\ge34$; the known
operator of weight $34$ gives $d=34$.

For \code{3}--\code{5} no search is needed: a Lean \emph{certificate} proves the bound from a theorem about the code family
plus a small computation on the file, in part by compiled Lean code. This is level~1 as well.
Only level~1 is called \emph{certified} in this paper. Nothing at level~1 depends on the agent's C++: the Lean program did the
whole search, so even a bug in the C++ could not invalidate the bound.

\subsection{Level 2: rules machine-checked, implementation validated to weight $W'$}

\paragraph*{Why a second level.} There are two programs for the same job:
\begin{center}\small
\begin{tabular}{lcc}
\hline\hline
 & agent's C++ & Lean program\\
\hline
speed & fast & usually $3$--$200$ times slower\\
proved correct & no & yes\\
\hline\hline
\end{tabular}
\end{center}
The cost of both grows steeply with $W$, so for some codes the trusted program cannot reach the claimed weight. Level~2
compares the two programs at the weights that the slow one can reach, up to some $W'$, and relies on the fast one
beyond. For \code{12} (claim $d\ge31$):
\begin{center}\small
\begin{tabular}{ccc}
\hline\hline
$W$ & Lean program & agent's C++\\
\hline
12 & nothing found (proved) & nothing found\\
$W'=18$ & nothing found (proved) & nothing found\\
30 & too slow & nothing found\\
\hline\hline
\end{tabular}
\end{center}
\emph{Proved}: $d\ge19$. \emph{Not proved, but supported by evidence}: $d\ge31$.

Think of an exact ruler that is only $18$~cm long and an untested one of $30$~cm. They agree over the first $18$~cm, and the long one is
then used to measure $30$~cm. One has good reason to believe the reading, but the last $12$~cm were never compared. Level~1
means that the exact ruler reached the end. One thing is better than in this picture: the laws the second ruler is built
on, the pruning rules, are not assumed but proved.

\paragraph*{The six requirements.} Each has a reason.
\begin{enumerate}
\item[(a)] \emph{Every rule of the agent's program is proved in Lean} (Sec.~\ref{app:rules}). The laws are right.
\item[(b)] \emph{The program is reviewed} by a different model, with each rule located in the code and its hypotheses
checked against the input. The wiring matches the laws.
\item[(c)] \emph{A verified checker for the same method is accepted up to a weight $W'$ below the claim.} This is a
machine-checked bound in its own right, $d>W'$.
\item[(d)] \emph{The agent's program agrees with the checker at every weight up to $W'$, job by job, node counts
included.} Agreeing on the final ``nothing found'' would be weak evidence, since both answers are the same at every
weight. Agreeing on the number of nodes in each of thousands of jobs means the two programs walked the same tree: the C++
prunes exactly where the proved rules allow, no more and no less. (An example from \code{14}, which is at level~1: for the Z sector at $W=30$
both programs have the same $13\,646$ roots and the same $61\,626\,735$ nodes, root by root. For \code{29} and \code{30} this held even at the
claimed weight: the C++ and the checker visited the same $2.2\times10^{11}$ and $3.9\times10^{10}$ nodes per sector.)
\item[(e)] \emph{The agent's run at the claimed weight is reproduced} from the archived sources, with the same counts. The
measurement is repeatable and the program that made it is the one that was reviewed.
\item[(f)] \emph{The rules and branches exercised below $W'$ are listed, and explicitly those that were not.} A rule
that never fires below $W'$ is not tested by the comparison in (d).
\end{enumerate}

\paragraph*{What level 2 cannot exclude.} A fault in the agent's C++ that shows only above $W'$. The comparison
(d) covers the weights up to $W'$; a step of the program that acts only above $W'$ is outside it, and its only
support is the proof of the rule (a) and the review (b). This is why level~2 is reported separately and never called
certified.

\paragraph*{Where the codes stand.} Table~\ref{tab:verify} gives the level of every code: $26$ at level~1, and
\code{11}, \code{12}, \code{21} and \code{22} at level~2, in part. On these four the
checker and the agent's program enumerate different objects (the checker re-derives the cover, or grows the same
root polygons with different rules), so (d) holds
by verdict but not by node count, and (e) is not met for \code{11} and \code{12}; they therefore meet level~2 only in part.

\section{Verification of the lower bounds}
\label{app:verify}

\subsection{What can go wrong}

A lower bound from a pruned search can fail in the ways discussed in Secs.~\ref{app:pruning} and~\ref{app:checkers}:
a false rule, rules with incompatible assumptions, a rule applied outside its hypotheses, or an ordinary bug; each
shows up only as ``nothing found''. Here we record, for each kind of failure, what was done about it and what was found.

\subsection{Three kinds of checks}

\paragraph*{Rules.} Each pruning rule of the agent's final programs was extracted and reviewed by a model different
from the solver, then stated and proved as a lemma in Lean~4 with Mathlib~\cite{demoura2021lean4,mathlib2020}; there
are about $330$ rules in all. A few rules describe the program itself (a loop, a table, a canonical-form routine);
for those the mathematics is proved for a Lean model of the procedure, and the correspondence with the C++ rests on
review and run-time checks. The Lean project contains the shared definitions (sector, logical operator, weight), the
closed-subset and majority rules, odd cuts and even weight, symmetry and normal forms (including the composition of
Sec.~\ref{app:pruning}), decomposition, the Moore bound for degrees three and four, per-family modules, the
certificates and the verified checkers.

No rule was false; a few hold under side conditions that the programs or the input checks verify.

\paragraph*{Certificates.} For \code{3}, \code{4} and \code{5}, a Lean theorem about the actual input file states
that every nontrivial logical operator of either type has weight at least $d$ and that one of weight $d$ exists.

\paragraph*{Verified checkers.} For search-based bounds, each method was given the checker of
Sec.~\ref{app:checkers} (Eq.~\eqref{eq:soundness}), instantiated for its own rules and search. Ten checkers cover the
agent's methods---slices and cycles; product slices with a shared budget; chordless polygons, including the bicycle
codes; polygons for column degrees four and five; covers of pure words; patch covers; flat covers over
$\mathbb{F}_{2^{11}}$; and a weight-$12$ variant after a relabelling. An eleventh, generic checker covers \code{23},
whose mixed column degrees none of these accepts.

No run is outstanding, and none returned a failing job. Four codes are at level~2: the checker of \code{21} is
stated only for $W\le28$, and for \code{11}, \code{12} and \code{22} the run at the claimed weight exceeds our compute
budget. The runs at the weights reached still machine-check $d\ge22$, $19$, $26$ and $38$, respectively---the
published bounds.

\paragraph*{What the pruning buys, measured.} The checkers are $3$--$200$ times slower than the agent's programs in
CPU time where the agent's run takes more than a minute. Building the \code{8} checker rule by rule showed that its two
structure-specific rules alone account for a factor of more than $100$ at weight $34$.

\subsection{Level reached by each code}

The two levels are defined and explained in Sec.~\ref{app:checkers}; level~1 is used wherever the full checker run
is affordable, and only level~1 is called certified. Table~\ref{tab:verify} gives the result code by code:
$26$ codes at level~1 and four at level~2.

\begin{table}[t]
\footnotesize
\caption{Independent checks of the agent's lower bounds; every run ended with all
jobs true. Level~1: machine-checked at the claimed weight. Level~2:
rules machine-checked, the agent's program validated only up to $W'$, and met only in part for the four codes
listed (both levels are defined in Sec.~\ref{app:checkers}). Times: checker wall time per sector on $\le24$ processes.}
\label{tab:verify}
\begin{ruledtabular}
\begin{tabular}{lll}
Codes & Machine-checked & How \\
\colrule
\multicolumn{3}{l}{\emph{Level 1: the claimed value ($26$ codes)}}\\
\code{3, 4, 5} & $d=32$, $36$, $40$ & certificate, $19$--$27$~s \\
\code{1, 2} & $d=32$ & checker, $4.0$--$10.9$~h \\
\code{6} & $d=42$ & checker, $6.3$--$7.9$~h \\
\code{7} & $d\ge32$ & checker, $13$~h \\
\code{8} & $d=35$ & checker, $17$~h \\
\code{9} & $d=26$ & checker, $570$~s \\
\code{10} & $d=32$ & checker, $12$~h \\
\code{13} & $d=25$ & checker, $5.7$~h \\
\code{14--19} & $d=32$--$36$ & checker, $10$--$24$~min \\
\code{20} & $d=40$ & checker, $5.0$--$6.1$~h \\
\code{23} & $d=20$ & checker, $45$~min \\
\code{24} & $d=24$ & checker, $4.6$--$5.3$~h \\
\code{25} & $d=20$ & checker, $5$~min \\
\code{26--28} & $d=24$, $28$, $30$ & checker, $\le8$~min \\
\code{29, 30} & $d=30$, $24$ & checker, $1.0$--$1.8$~h \\
\multicolumn{3}{l}{\emph{Level 2, in part ($4$ codes)}}\\
\code{11} & $W'=20$: $d\ge22$ (claimed $46$) & checker, $\le1.5$~h \\
\code{12} & $W'=18$: $d\ge19$ (claimed $31$) & checker, $\le1.5$~h \\
\code{21} & $W'=24$: $d\ge26$ (claimed $32$) & checker, $\le6$~h \\
\code{22} & $W'=36$: $d\ge38$ (claimed $54$) & checker, $\le1.7$~h \\
\end{tabular}
\end{ruledtabular}
\end{table}

\section{Limitations}
\label{app:limits}

\begin{itemize}
\item \textbf{One attempt per code, one model.} Language-model runs are not deterministic; we have not measured the
spread of times or the rate of failure across repeated runs. 
\item \textbf{Experience.} The agent's times are those of a solver with a memory of earlier codes, and the order of
the codes affects them. This is the point of an adaptive learner, but it means the times are not those of a cold
start.
\item \textbf{Published bounds.} For \code{6}--\code{30} the agent was given the published bounds and operators. They save
time (no need to climb through small weights) but do not enter the lower bound, which must come from the agent's own
completed search.
\item \textbf{Bounds that are not machine-checked.} The four level-2 codes report lower bounds beyond the weights
$W'$ at which their verified checkers stop (Table~\ref{tab:verify}); the part above $W'$ rests on the agent's
programs and should be read as claims with strong but not formal support. Level~2 cannot exclude a fault that
appears only above $W'$. Of the $26$ exact values, $25$ are therefore backed by level-1 certification; the
exception is \code{11}, which reports an exact value (its upper and lower bounds meet) but whose machine-checked
lower bound is only $d\ge22$.
\item \textbf{Comparison.} QEDist was run with default settings and a 4-h cap, not tuned per code, and on a shared host.
For small codes or small distances a generic exhaustive search is the better tool: it finishes in seconds and needs no
reasoning.
\end{itemize}

\paragraph*{Data and code availability.}
The agentic solver, the memory library containing the agent's notes and programs for each code, the input check matrices and results for all 30 codes, and the Lean~4 verification project are publicly available at \url{https://github.com/hongyehu/AgentQED}.

\bibliography{refs}